\documentclass[letterpaper,twocolumn,10pt]{article}
\usepackage{usenix-2020-09}

\usepackage{tikz}
\usepackage{amsmath}
\usepackage{amssymb}
\providecommand{\Description}[2][]{}
\usepackage[labelfont=bf,font=small]{caption}[=v3.5]
\usepackage[inline]{enumitem}
\usepackage{graphicx}
\usepackage{placeins}
\usepackage{array}
\usepackage{xcolor}
\usepackage{pifont}
\usepackage{footmisc}
\usepackage{multirow}
\usepackage{booktabs}
\usepackage{multicol}
\usepackage{subfiles}
\usepackage[normalem]{ulem}
\usepackage[labelformat=simple]{subcaption}
\usepackage[most]{tcolorbox}

\setlist[itemize]{topsep=2pt,partopsep=1pt,itemsep=1pt,parsep=0pt,leftmargin=1em}
\setlist[enumerate]{topsep=2pt,partopsep=1pt,itemsep=0.5pt,parsep=0pt}

\definecolor{myblue}{HTML}{0E6B80}

\hypersetup{linkcolor={blue!60!black}}

\newtcolorbox[auto counter]{lesson}{%
  breakable, enhanced,
  colback=myblue!6, colframe=myblue!55, boxrule=0.6pt, arc=2pt,
  left=6pt, right=6pt, top=4pt, bottom=4pt,
  before upper={\emphbf{Lesson~\#\thetcbcounter:}\ }%
}

\graphicspath{{./figures/}}

\makeatletter
\renewcommand{\sectionautorefname}{\S\@gobble}
\renewcommand{\subsectionautorefname}{\S\@gobble}
\renewcommand{\subsubsectionautorefname}{\S\@gobble}
\providecommand\@adddotafter[1]{#1.}
\renewcommand\subsection{\@startsection{subsection}{2}{\z@}%
  {-.75\baselineskip \@plus -2\p@ \@minus -.2\p@}%
  {.25\baselineskip}%
  {\normalfont\normalsize\bfseries}}
\renewcommand\subsubsection{\@startsection{subsubsection}{3}{\z@}%
  {-.5\baselineskip \@plus -2\p@ \@minus -.2\p@}%
  {.2\baselineskip}%
  {\normalfont\normalsize\bfseries}}
\makeatother

\newcommand{\emphbf}[1]{\textbf{\emph{#1}}}
\newcommand{\subfigref}[2]{\hyperref[#1]{\autoref*{#1}(#2)}}

\DeclareRobustCommand{\circled}[1]{\ding{\numexpr181+#1\relax}}

\makeatletter
\DeclareRobustCommand{\sys}{\texorpdfstring{{E{\fontsize{0.8\dimexpr\f@size pt\relax}{\f@baselineskip}\selectfont LSA}}}{ELSA}}

\makeatother

\begin{document}

\date{}

\makeatletter
\patchcmd{\@maketitle}{\vbox to 1.15in}{\vbox to 1.38in}{}{}
\makeatother

\title{\Large \bf Let It Go: Reliable Online Evolution of \\ System Policies with Humans Out of the Loop}

\author{
{\rm Jiahao Zhou\qquad Chengliang Lin\qquad Mingkai Dong\qquad Haibo Chen}\\
Shanghai Jiao Tong University\\
{\normalsize\rm\texttt{\{jiahaozhou, chenglianglin, mingkaidong, haibochen\}@sjtu.edu.cn}}
}

\maketitle

\begin{abstract}

  Large language models (LLMs) can synthesize system policies that outperform expert designs, and shifting production workloads require evolving these policies continuously online.
  Yet LLM-generated code is unreliable and still requires human review before deployment, making humans the bottleneck.
  Under policy-mechanism separation, an isolated policy affects the system only through its returned decisions, reducing correctness to checking each decision against rules of the fixed mechanism rather than verifying ever-changing policy code.
  We present {\sys}, a runtime for online LLM policy evolution with no human in the loop.
  {\sys} checks every decision with a per-mechanism checker proved sufficient and necessary in Lean~4, isolates unrestricted policy code in a policy-tailored WebAssembly sandbox, and falls back to a default policy on any rejection or fault.
  Off the critical path, {\sys} evolves policies on sampled traffic and switches online via LLM-generated state migration.
  Across CacheLib and Megatron-LM context parallelism, {\sys} cuts cache misses by up to 15.8\% and raises hit ratio by up to 3.78 percentage points on fixed workloads and 1.03--1.76 percentage points under multi-week drift, while speeding up attention by 1.20--1.92$\times$ and end-to-end training by 1.27--1.94$\times$.
  Its sandbox keeps isolation overhead within 3--6\% over native C versus 13--141\% under general WebAssembly, while state migration raises post-switch hit ratio by up to 3.95 percentage points over unmigrated state with sub-millisecond pauses.

\end{abstract}

\vspace{-5pt}
\section{Introduction}

Large language models (LLMs) can now generate and evolve code at scale to optimize computer systems, yet ensuring correctness before production deployment still demands extensive human testing and review~\cite{googlereview,googlellmmigration,alphaevolve}.
Manual assurance cannot match the pace of rapid code evolution, making humans the core bottleneck in continuously optimizing systems.

Breaking this bottleneck is especially critical for \emph{policies}, which directly govern system performance and must evolve continuously with the ever-changing workloads.
Policies shape end-to-end efficiency. For example, in long-context training with context parallelism (CP), the load-balancing policy across GPUs determines utilization and training speed~\cite{megatronlm,transformerengine,deepspeed-ulysses}; in caching systems, the residency and eviction policy determines hit ratio, request latency, and backend load~\cite{cachelib}.
Meanwhile, production workloads change continuously~\cite{twittercache,alibabatraces}, so no single static policy stays optimal and policies must evolve with the workload.
Online adaptive algorithms~\cite{arc,lecar,cacheus} switch only among preset policies, falling short when a workload outgrows those presets.
In contrast, LLMs synthesize new policies tailored for the workloads, matching or beating expert designs in scheduling, cache eviction, and congestion control~\cite{alphaevolve,policysmith,funsearch,adrs}.

However, LLM-generated policy code is unreliable, so existing policy search still relies on human review before deployment.
Among 2,204 compiling candidates from our searches, 3.8\% return illegal decisions and 4.8\% trigger out-of-bounds memory accesses or timeouts.
Replacing human review by having an LLM generate a formal proof for each candidate policy~\cite{alphaverus,autoverus,ken} falls short as well.
When policies use complex mutable data structures, loops, floating-point scoring, and concurrency, synthesizing global invariants and termination proofs automatically is slow and brittle, confining search to simple code and rejecting high-performance policies whose proofs fail to converge.
This paper therefore asks: \emph{can an LLM continuously evolve policies online for a live system's workload with no human in the loop?}

Our key observation comes from policy-mechanism separation~\cite{hydra}, where the policy only selects a \emph{decision} (such as a victim slot in caching systems) and the mechanism performs the actual system operations.
As long as an isolated policy affects the mechanism only through its returned decisions, system correctness depends only on whether each executed decision is \emph{legal}, regardless of the policy's internal logic.
This shifts correctness assurance from proving ever-changing policy code to checking each concrete decision's legality before execution, falling back to the system's built-in \emph{default policy} (such as LRU) upon rejection.
Crucially, because online evolution updates only the policy while the mechanism stays fixed, the conditions for a legal decision remain identical across all policies.
Developers can therefore build one \emph{decision checker} offline rather than re-verifying every new policy, removing humans from the online loop.

Turning this observation into a system that continuously evolves policies online with no human in the loop faces three challenges.
First, the \emph{decision checker} needs to be both \emph{sufficient} and \emph{necessary}, because unlike human developers who rarely hit obscure corner cases, score-driven LLM search systematically turns checker flaws in either direction into correctness failures or lost performance.
A sufficient checker admits no decision that violates system correctness, while a necessary checker rejects no decision that preserves correctness.
Without sufficiency, score-driven search exploits missed checks to inflate metrics~\cite{aicudaengineer}, such as a pool's cache policy evicting an item from another pool to keep its own items cached, corrupting cache memory.
Without necessity, checks that encode human intuitions reject legal policies that perform better precisely by going beyond them, such as requiring each data chunk to reside on one GPU, rejecting CP policies that replicate hot data to save communication.
However, writing checks by hand and testing them easily violates either property, with both kinds of bugs appearing in upstream fixes~\cite{sev,schedext_cve2025,schedext_migfix} and our source-code audit of mature systems~\cite{ghost,cacheext,schedext}.
Even in our own initial hand-written CacheLib checker, missed checks let illegal outputs slip through on 2.13\% of search-candidate decisions, while an overly strict rule rejected 100\% of candidates when all resident items were held by active readers (\autoref{sec:eval:recovery}).

Second, policy code needs to be isolated so that it cannot corrupt or stall the in-process mechanism directly and bypass decision checking.
However, existing isolation mechanisms cannot provide both full expressiveness and low runtime overhead.
eBPF verifiers~\cite{cacheext,schedext} forbid unbounded loops, floating-point math, and custom pointer structures, which blocks high-performing designs including the winning caching policies discovered in our searches.
Conversely, general-purpose WebAssembly (WASM) runtimes~\cite{wasm,wasmtime} support unrestricted code but incur high overhead, slowing policy execution by 13\% in CacheLib and 141\% in CP.

Third, sustaining high performance as live workloads shift requires continuously replacing the online policy without suffering cold-start degradation or stalling live traffic.
Many high-performance policies rely on state built over time, such as queues and frequency histories in cache eviction.
Starting a new policy with empty metadata causes a \emph{cold-start cliff} that takes over 20 hours on our production trace to close within 0.35 percentage points of migrated state.
Unlike online adaptive systems~\cite{cacheus}, which share pre-defined metadata across preset policies to avoid cold start, each generated policy invents custom data structures unknown before deployment, so accumulated state cannot be shared directly across switches.

We present {\sys}, a runtime that lets LLMs continuously evolve policies for live workloads with no human in the loop.
{\sys} follows one core principle: \emph{guarantee correctness once at the mechanism, and give the LLM free rein to evolve policies for performance}.
Mechanism-level guarantees ensure that flawed generated code causes at most a brief performance dip rather than a correctness failure.
{\sys} can therefore leave both policy design and state migration to LLM generation.

For \emph{legality}, {\sys} checks every emitted decision before execution with a verified sufficient and necessary decision checker, falling back to the mechanism's trusted default policy upon rejection.
Instead of modeling policy code, the developer models only how the mechanism executes an arbitrary decision and its fallback path, together with its correctness specification and checker conditions, in about 1,200 lines of Lean~4~\cite{lean4} per system.
Lean then proves once offline across all system sizes that any accepted decision satisfies the specification across all reachable states (\emph{sufficiency}), while every rejected decision, if executed directly, violates the specification in some reachable state where the policy sees the same inputs (\emph{necessity}), ruling out overly strict checks.

For \emph{safety}, {\sys} isolates policies with low overhead in a WASM sandbox tailored to policy execution, and falls back to the default policy on any fault or timeout.
General-purpose WASM runtimes incur steep per-call overhead to support reentrant calls, cross-boundary data copying, and inline instruction counting.
Policy execution needs none of these capabilities.
{\sys} therefore streamlines non-reentrant call entry and exit, maps read-only host inputs in place without copying, and offloads hang detection to a background watchdog.
As a result, {\sys} preserves full code expressiveness and hardware-enforced isolation at near-native speed.

For \emph{effectiveness}, {\sys} runs an asynchronous off-critical-path loop that evolves policies on sampled traffic whenever performance lags or inputs drift.
In stateful policies, {\sys} avoids the cold-start cliff without pre-defined metadata via \emph{state migration}, where an LLM-generated migration function translates the old policy's state into the new policy's state.
Seeing both the old and candidate policies, the LLM jointly evolves the candidate and migration function by scoring both post-migration and steady-state performance, filtering out lossy migrations so winners start warm.
To avoid stalling traffic, {\sys} migrates the read-only old state in the sandbox while the default policy temporarily serves and logs interim requests, then rapidly replays this short log in the background before switching.
If migration faults or times out, {\sys} aborts and resumes the intact old policy.

We integrate {\sys} into CacheLib~\cite{cachelib} for stateful cache eviction and into Megatron-LM~\cite{megatronlm} for stateless CP load balancing.
In CacheLib, {\sys} cuts read misses by up to 15.8\% and raises hit ratio by up to 3.78 percentage points over the strongest tuned baseline, gaining 1.03--1.76 percentage points under multi-week drift.
In CP, {\sys} speeds up attention by 1.20--1.92$\times$ and full training steps by 1.27--1.94$\times$ over the fastest baseline.
Our WASM sandbox keeps execution overhead within 3--6\% of native C versus 13--141\% under Wasmtime while isolating the host from all injected faults.
Finally, LLM-generated state migration raises post-switch hit ratio by up to 3.95 percentage points over unmigrated policy state while keeping switch pauses below 1\,ms.

This paper makes the following contributions:
\begin{itemize}
\item We show that policy-mechanism separation reduces the correctness assurance of evolving policies to a one-time, policy-independent check on emitted decisions, and we analyze three challenges in closing the online loop: checker sufficiency and necessity, expressive low-overhead isolation, and online state migration (\autoref{sec:motivation}--\autoref{sec:challenges}).
\item With the principle of ensuring correctness once at the mechanism so the LLM has free rein to evolve policies for performance, we design {\sys}, combining a Lean-verified decision checker, a WASM sandbox tailored to policy execution, and closed-loop online evolution with state migration (\autoref{sec:design}).
\item We integrate {\sys} into CacheLib and Megatron CP and evaluate its effectiveness and overhead (\autoref{sec:casestudies}--\autoref{sec:eval}).
To our knowledge, {\sys} is the first system to show that proper runtime infrastructure enables LLMs to continuously evolve policy code in live systems with no human in the loop.
\end{itemize}

\section{Background}
\label{sec:background}
This section reviews policy-mechanism separation and our two target systems, CacheLib and Megatron-LM.

\subsection{Policies and Mechanisms}
\label{sec:bg:policy}

Many systems separate policy from mechanism~\cite{hydra} so decision heuristics can evolve independently of core execution logic.
The mechanism performs the underlying operations, such as managing cache memory or running distributed GPU kernels, and invokes the policy through a narrow interface to obtain a \emph{decision}.
Systems typically provide a \emph{default policy} for out-of-the-box use while letting developers plug in workload-specialized policies for higher performance.
Because these policies are traditionally written and reviewed by engineers, production systems usually run them directly in the mechanism's address space to minimize call overhead.

\subsection{Cache Eviction in CacheLib}
\label{sec:bg:cache}

\begin{figure}[t]
  \centering
  \includegraphics[width=0.9\linewidth]{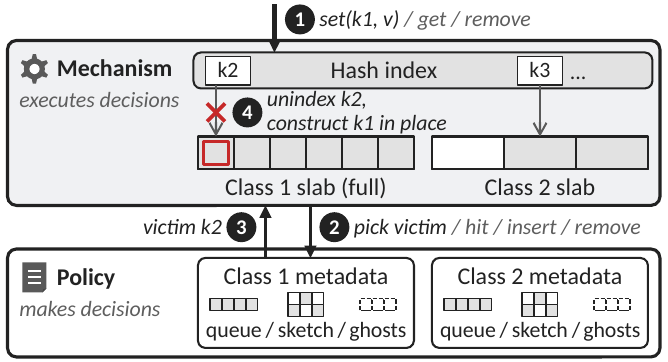}
  \vspace{-10pt}
  \caption{CacheLib architecture and eviction workflow.
  Steps~\circled{1}--\circled{4} trace \texttt{set(k1,v)} evicting \texttt{k2} from full Class~1 slab to construct \texttt{k1}.
  }
  \Description{Schematic of CacheLib in two layers. The top layer, the mechanism, holds a global hash index above one slab per size class. Class 1 has six small occupied slots and is full, and class 2 has three large slots with one free. Thin gray arrows point from index entries k2 and k3 to their slots. The bottom layer, the policy, holds the metadata of each class, a queue, a sketch, or ghosts, aligned under its slab. The set(k1, v), get, and remove requests enter the hash index from the top along one arrow. The mechanism asks the class 1 metadata to pick a victim along an arrow that also carries hit, insert, and remove notifications, receives victim k2, removes k2 from the hash index, and constructs k1 in its slot.}
  \vspace{-15pt}
  \label{fig:bg-cache-workflow}
\end{figure}

In caching engines such as CacheLib~\cite{cachelib}, \emph{cache eviction} reclaims space in bounded memory by selecting a resident \emph{victim} item to discard when an insertion finds memory full.
As shown in \autoref{fig:bg-cache-workflow}, CacheLib's storage mechanism owns a global hash index and divides memory into fixed-size \emph{slabs}, each assigned to a \emph{size class} of equal-sized \emph{slots}, while its eviction policy maintains per-class \emph{metadata} without accessing cache memory or the index.
When \texttt{set(k1, v)}~\circled{1} targets a full class (Class~1), the mechanism asks that class's policy for a victim \texttt{k2}~\circled{2}--\circled{3}, skipping items referenced by active readers, and unindexes \texttt{k2} to construct \texttt{k1} \emph{in place} in its slot~\circled{4}.
Outside eviction, \texttt{get}, \texttt{set}, and \texttt{remove} notify the class policy of hits, inserts, and removals.

The eviction policy directly governs cache hit ratio by deciding which items stay resident~\cite{cachelib}.
Built-in policies use fixed heuristics, where LRU evicts by recency while 2Q~\cite{twoq} and TinyLFU~\cite{tinylfu} maintain segmented queues, ghost histories, or frequency sketches to filter out one-hit scans.
These policies are inherently \emph{stateful}, relying on access history accumulated over hours of traffic to make accurate decisions.
However, because production workloads vary widely in access patterns~\cite{twittercache}, any mismatch between a fixed heuristic and the live access pattern degrades hit ratio.
At production scale, a 1--3 percentage-point hit-ratio gain already cuts backend misses by 5--15\% at typical 70--80\% hit ratios, saving substantial DRAM capacity~\cite{cliffhanger,lhd} and millions of dollars in annual backend bandwidth and fleet TCO~\cite{midgress,cachesack}.

\subsection{Context Parallelism Load Balance in Megatron}
\label{sec:bg:cp}
\label{sec:bg:gap}

\begin{figure}[t]
    \centering
    \includegraphics[width=0.9\linewidth]{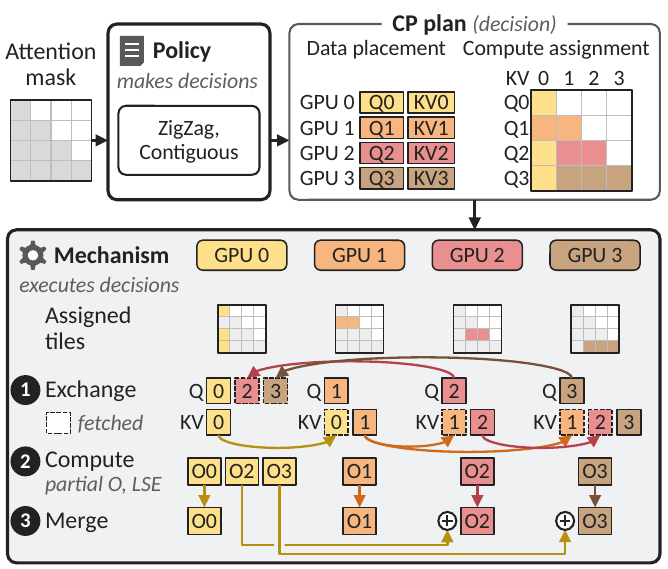}
    \vspace{-10pt}
    \caption{CP attention workflow.
    Colors denote GPUs, and steps~\circled{1}--\circled{3} trace the mechanism executing the CP plan.}
    \Description{A causal 4 by 4 attention mask enters a CP policy, which emits a CP plan made of a data placement, where GPU i holds Q block i and KV block i, and a compute assignment grid colored by GPU. Below, four GPU columns show each GPU's assigned tiles, the Q and KV blocks it holds or fetches along colored arcs from their holders, the partial outputs it computes, and the merge of GPU 0's partial outputs for rows 2 and 3 into the outputs on GPU 2 and GPU 3.}
    \vspace{-10pt}
    \label{fig:bg-cp-workflow}
\end{figure}

In distributed training systems such as Megatron-LM~\cite{megatronlm}, context parallelism (CP) distributes long-sequence attention across $P$ GPUs and merges their partial results~\cite{deepspeed-ulysses,ringattention,zigzag,usp}.
CP partitions the sequence's query (Q) and key-value (KV) tensors into fixed-size \emph{data blocks}.
As shown in~\autoref{fig:bg-cp-workflow}, attention across these (Q, KV) block pairs forms the grid of \emph{tiles} on the left, where shaded (\emph{non-empty}) tiles require computation and white tiles are masked out.
Once per training step, a stateless CP policy maps this mask to a \emph{CP plan}.
The plan specifies a \emph{data placement} assigning data blocks to GPUs (e.g., GPU~$i$ holds \texttt{Q}$i$ and \texttt{KV}$i$) and a \emph{compute assignment} coloring each non-empty tile by the GPU executing it (e.g., assigning extra tiles $(2,0)$ and $(3,0)$ to lightly loaded GPU~0).

At the bottom of \autoref{fig:bg-cp-workflow}, the mechanism executes the plan in three stages.
In \emph{Exchange}~\circled{1}, each GPU keeps local blocks and fetches remote Q and KV blocks (dashed in \autoref{fig:bg-cp-workflow}) needed by its assigned tiles via selective \texttt{all-to-all}, e.g., GPU~0 fetches \texttt{Q2} and \texttt{Q3} while sending \texttt{KV0} to GPU~1.
In \emph{Compute}~\circled{2}, each GPU runs attention kernels~\cite{flashattention,flashattention3,flexattention,flashattention4} on its assigned tiles to produce partial outputs and log-sum-exp ($\mathrm{LSE}$) Softmax statistics, e.g., partial \texttt{O0}, \texttt{O2}, and \texttt{O3} on GPU~0.
In \emph{Merge}~\circled{3}, partial outputs return to each Q block's home GPU for associative, commutative $\mathrm{LSE}$-weighted merging, e.g., GPU~0 sends partial \texttt{O2} and \texttt{O3} to GPUs~2 and~3.

At long context lengths, attention dominates step time, and because all GPUs synchronize each step, the CP policy directly governs training throughput by bounding the slowest GPU's compute and communication.
Even on a uniform causal mask, naive Contiguous slicing assigns the last GPU nearly $2\times$ the average work, motivating causal-balanced policies such as ZigZag~\cite{zigzag}, Striped Attention~\cite{stripedattention}, and DISTFLASHATTN~\cite{distflashattn}.
Production training further packs variable-length documents per sequence~\cite{wlbllm,dcp} under sparse rules such as sliding windows, attention sinks, and block diffusion~\cite{longformer,bigbird,streamingllm,blockdiffusion,llada2}, shifting non-empty tile density across GPUs and steps.
Recent systems show that eliminating this CP imbalance speeds up attention by $2$--$5\times$ and end-to-end cluster training by $1.2$--$1.5\times$~\cite{wlbllm,dcp,ultraattn}, making workload-aware CP load balancing critical at scale.

\section{Motivation}
\label{sec:motivation}
\textbf{Shifting Workloads Outgrow Fixed Policies.}
\label{sec:motivation:opportunity}
Static policies degrade as live workloads shift~\cite{twittercache,cacheus}.
On a 31-day block-storage trace~\cite{alibabatraces}, an eviction policy tailored to initial traffic leads the best built-in baseline by 1.19--3.93 percentage points daily through day~16, yet falls 2.26--4.72 points behind after an access-pattern shift.
Likewise, fixed CP schedules such as ZigZag~\cite{zigzag} lose balance as sparse masks and packed document lengths vary (\autoref{sec:bg:gap}).
Online adaptive methods~\cite{lecar,cacheus} switch or blend preset policies, but cannot invent new structures when workloads outgrow those presets.

\textbf{LLM Search Tailors New Policies to Workloads.}
Instead of relying on presets, evolutionary LLM search~\cite{funsearch,alphaevolve,adrs,policysmith} iteratively proposes policy code with custom data structures, scores candidates on workload traces, and feeds scores back to guide refinement.
Such search matches or outperforms expert designs across scheduling~\cite{alphaevolve}, caching and congestion control~\cite{policysmith}, and our target systems (\autoref{sec:eval}).
However, existing frameworks run offline on static benchmarks rather than evolving policies continuously online as workloads shift.

\textbf{Generated Policies Violate Safety and Legality.}
\label{sec:motivation:risk}
Deploying generated policies online requires both \emph{safety}, meaning policy code cannot corrupt memory or stall execution, and \emph{legality}, meaning every returned decision preserves system correctness when executed by the mechanism.
Unreviewed LLM outputs frequently violate both, as 3.8\% of 2,204 compiling candidates in our searches return illegal decisions and 4.8\% trigger out-of-bounds accesses or exhaust time or memory budgets.
Even a single wild memory write or illegal victim slot can crash a live cache, and a skipped or duplicated attention tile silently corrupts training gradients.

\textbf{Per-Policy Code Assurance Does Not Scale.}
\label{sec:motivation:assurance}
Every generated policy therefore requires correctness assurance before deployment, yet assuring each candidate's code either fails to automate online or restricts the policy space.
\emph{Human review and testing} remain the standard gate before production deployment~\cite{googlereview,googlellmmigration}, but engineers must manually inspect and test each new policy before rollout and cannot keep pace with continuous evolution across shifting workloads.
\emph{Per-policy formal verification} automates online deployment with guaranteed safety and legality, yet confines search to simple, provable code and misses higher-performing policies.
Given a human-written specification and system model, an LLM generates both each candidate policy and its proof~\cite{alphaverus,autoverus}, and once the theorem prover checks the proof, the candidate's safety and legality are guaranteed without human review.
However, because every search iteration changes the policy code, the prover must verify each candidate.
For complex policies with custom mutable structures, loops, floating-point scoring, and concurrency, automated invariant and termination proofs are slow and often fail to converge, rejecting valid candidates.

\section{Key Insight}
\label{sec:insight}
\label{sec:insight:checker}
Per-policy code assurance struggles because it must reason statically about ever-changing \emph{policy code} across all possible future inputs (\autoref{sec:motivation:assurance}).
We observe that under policy-mechanism separation (\autoref{sec:bg:policy}), an isolated policy affects the system only through the concrete \emph{decision} it returns on each call.
Even if a policy runs complex loops, pointer updates, and floating-point scoring over custom data structures, it ultimately emits just one concrete output, such as a victim slot ID in CacheLib or a block-and-tile plan in CP.
Instead of proving program invariants across all inputs, a lightweight \emph{decision checker} needs only check that concrete output against current mechanism state and fall back to the default policy on rejection.

Furthermore, because the same fixed mechanism executes every decision regardless of which policy produced it, decision legality depends solely on the mechanism rather than the policy.
Developers can therefore build one mechanism-level checker offline to validate every decision before execution, enforcing legality online while leaving the LLM free to evolve arbitrary policy code.

\section{Challenges}
\label{sec:challenges}

However, turning this insight (\autoref{sec:insight}) into a live system that evolves policies online with no human in the loop is non-trivial.
Recent systems such as cache\_ext~\cite{cacheext} and sched\_ext~\cite{schedext} already pair the static eBPF verifier with hand-written C checks and default fallback, and PolicySmith~\cite{policysmith} builds on them to deploy policies from offline LLM search.
Yet evolving policies continuously online exposes three technical challenges beyond what these systems support.

\subsection{Checker Sufficiency and Necessity}
\label{sec:insight:legality}

Evolving policies online with no human in the loop requires a decision checker that is both \emph{sufficient} and \emph{necessary}, because score-driven LLM search systematically exposes and turns flaws in either direction into correctness failures or lost performance.
A sufficient checker admits no decision that violates system correctness, while a necessary checker rejects no decision that preserves correctness.
Without sufficiency, an optimizing LLM actively exploits missed checks that human developers rarely hit to inflate its score~\cite{aicudaengineer}, such as evicting items from another cache size class to preserve local hits while overflowing smaller slots (\autoref{sec:case:cachelib}).
Without necessity, overly strict checks that encode human assumptions block the unconventional valid strategies where LLM search achieves its largest gains, such as CP policies that replicate hot data blocks across GPUs (\autoref{sec:case:cp}).

However, hand-writing and testing a checker cannot guarantee either property, because finite tests cover only a fraction of mechanism states, fallback paths, and inputs.
Even mature, heavily tested systems exhibit flaws in both directions across upstream bug fixes~\cite{sev,schedext_cve2025,schedext_migfix} and our audit of source code, including missed victim-isolation and CPU-bounds checks in cache\_ext~\cite{cacheext} and sched\_ext~\cite{schedext_cve2025} as well as rejected valid task placements in ghOSt~\cite{ghost} and sched\_ext~\cite{schedext,schedext_migfix}.
Even in our own initial hand-written CacheLib checker, missed checks let illegal outputs slip through on 2.13\% of search-candidate decisions, while an overly strict non-empty rule rejected 100\% of candidates whenever all resident items were held by active readers (\autoref{sec:eval:recovery}).

\subsection{Expressive, Low-Overhead Isolation}
\label{sec:insight:safety}

Decision checking guarantees correctness only if policy code is isolated in memory and execution time so that it cannot corrupt or stall the mechanism directly and bypass the checker.
At the same time, isolation must preserve full code expressiveness for the LLM to invent custom data structures and scoring logic, while keeping per-call overhead low.

However, existing isolation mechanisms cannot provide both full expressiveness and low runtime overhead.
Static bytecode verifiers such as eBPF~\cite{cacheext,schedext} achieve near-native speed, but forbid unbounded loops, floating-point math, and arbitrary pointer structures.
For instance, cache\_ext~\cite{cacheext} confines policies to manipulating pre-built linked lists, severely restricting the policy space and degrading the quality of discovered policies (\autoref{sec:eval:perpolicy}).
Conversely, process isolation adds cross-process IPC to every call, while general-purpose WebAssembly (WASM) runtimes~\cite{wasm} incur high per-call overhead~\cite{notsofast,wasmtransitions,bpftime}.
Under Wasmtime~\cite{wasmtime}, policy execution slows by 13\% in CacheLib and 141\% in CP (\autoref{sec:eval:overhead}), eroding the policy's gains.

\subsection{Stateful Evolution Across Generated Policies}
\label{sec:insight:effect}

Sustaining high performance under shifting workloads requires continuously replacing the online policy without suffering cold-start degradation.
Many policies rely on internal state accumulated over time to make effective decisions.
For instance, cache eviction policies warm up queues and frequency histories over hours of requests (\autoref{sec:bg:cache}).
Deploying a new cache policy with empty metadata causes a severe \emph{cold-start cliff}, starting 1.47 percentage points behind migrated state on Twitter cluster~50~\cite{twittercache} and taking over 20 hours to close within 0.35 percentage points (\subfigref{fig:eval-handoff}{c}), erasing the gains of frequent adaptation.

However, preserving accumulated state without stalling traffic is difficult when policies are synthesized online.
Prior systems such as cache\_ext~\cite{cacheext} and sched\_ext~\cite{schedext} cannot preserve policy state across switches, while adaptive caches such as Cacheus~\cite{cacheus} avoid cold start only by sharing pre-defined metadata across preset policies.
In contrast, each LLM-generated policy invents custom metadata structures unknown before deployment (for example, multi-tier queues, frequency tables, and ghost histories in cache eviction), so state cannot be shared directly across switches.
Moreover, a live system must keep serving incoming requests during a switch rather than pausing traffic.

\section{{\sys} Design}
\label{sec:design}
{\sys} is a runtime that evolves policies online with no human in the loop while solving the challenges above.

\subsection{Overview}
\label{sec:design:overview}

\begin{figure*}[t]
  \centering
  \includegraphics[width=0.85\linewidth]{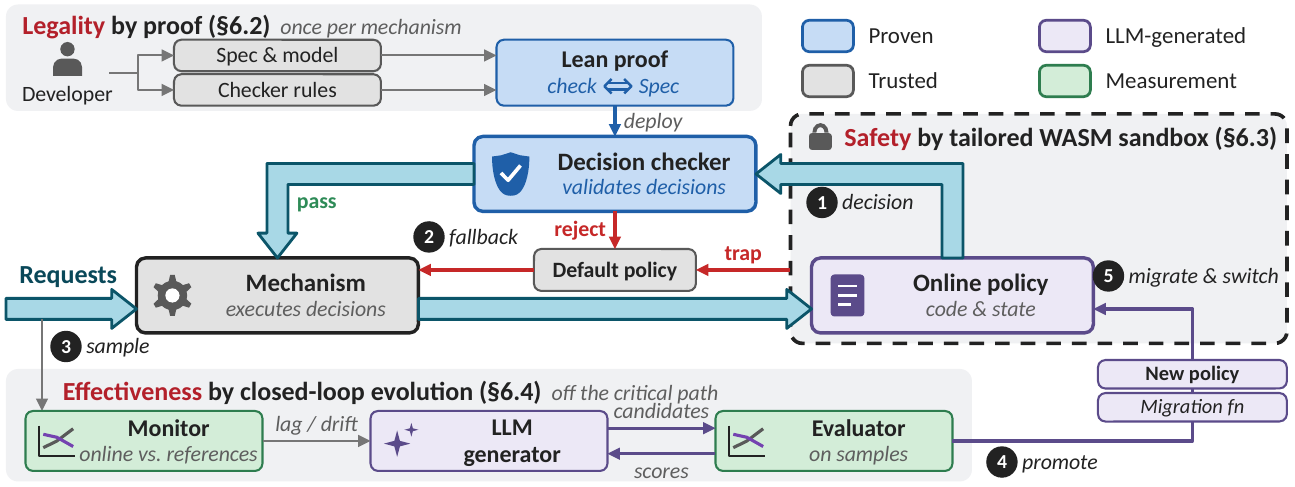}
  \vspace{-10pt}
  \caption{Overview of {\sys}.}
  \Description{Architecture diagram. At the top left, a developer provides both a specification and mechanism model and checker rules in parallel to Lean, which proves sufficiency and necessity and deploys the decision checker. In the middle, incoming requests enter the mechanism (which holds a default policy) and drive a wide critical-path loop: the mechanism calls the online policy inside the WASM sandbox on the right, the online policy returns a decision to the decision checker, and a passing decision returns to the mechanism; both a checker rejection and a sandbox trap or timeout route directly to the default policy. Along the bottom, sampled requests feed a monitor comparing the online policy against reference policies that triggers an LLM generator on the left and an evaluator on samples on the right; the evaluator's promotion arrow carries the winning new policy and migration function into the WASM sandbox to migrate state and switch the online policy.}
  \vspace{-10pt}
  \label{fig:design-overview}
\end{figure*}

{\sys}'s design follows one unifying principle, namely to \emph{guarantee correctness once at the mechanism, and give the LLM free rein to optimize performance}.
Rather than restricting or verifying generated policy code, {\sys} enforces isolation and decision legality at the mechanism boundary and falls back to a default policy whenever a call fails.
As a result, a faulty policy causes at most a temporary performance dip rather than a correctness failure, leaving the LLM free to invent arbitrary data structures, scoring heuristics, and state-migration logic guided by live feedback.

\autoref{fig:design-overview} shows how {\sys} realizes this principle across critical-path execution, offline verification, and off-critical-path evolution.
On the critical path (middle), the mechanism invokes the online policy inside a WASM sandbox tailored for policy execution (\autoref{sec:design:safety}) and checks each returned decision~\circled{1}.
If the checker rejects the decision or the sandbox traps on a fault or timeout, the mechanism falls back to its trusted default policy~\circled{2}.
To establish that checker once per mechanism (top), the developer provides a correctness specification, a concise mechanism model, and checker rules that Lean proves sufficient and necessary (\autoref{sec:design:legality}).

Off the critical path (bottom), {\sys} evolves the online policy asynchronously as workloads shift (\autoref{sec:design:effectiveness}).
On a dedicated cluster node receiving a small sample of requests~\circled{3}, a monitor compares the online policy against built-in and previously evolved \emph{reference policies}, triggering LLM search on performance lag or input drift.
When a candidate (paired with a generated state-migration function in stateful systems) outperforms the online policy, {\sys} promotes it~\circled{4} and transactionally migrates state into a new sandbox before switching~\circled{5}.

\subsection{Legality: A Proven Decision Checker}
\label{sec:design:legality}

To guarantee checker sufficiency and necessity (\autoref{sec:insight:legality}), {\sys} formally verifies the decision checker and its fallback once per mechanism in Lean~4~\cite{lean4} (Appendix~\ref{app:formal}).
Instead of relying on unverified hand-picked checks, the developer supplies a \emph{mechanism model} of decision execution and fallback, an end-to-end correctness specification (\emph{Spec}), and the candidate checker rules (\emph{check}).
For example, in CacheLib, the model captures slab slot reuse and LRU fallback, \emph{Spec} requires reads to return the latest written value without evicting referenced items, and \emph{check} verifies that a victim names a live item in the requesting size class.
On the mechanism model, {\sys} proves that \emph{check} accepts a decision if and only if executing it directly satisfies \emph{Spec} across all reachable states matching the policy's inputs, while falling back to the default policy on rejection always preserves \emph{Spec}.

For \emph{sufficiency}, Lean verifies both the \emph{check}-accepted execution path and the default fallback path on the mechanism model, proving that the mechanism satisfies \emph{Spec} across all valid runtime states regardless of what the policy returns.
For stateless mechanisms such as CP, the proof shows in one step that valid block placement and exact-once tile coverage combined with associative Softmax merging algebraically matches single-GPU execution on every input.
For stateful mechanisms such as CacheLib, Lean uses step induction across arbitrary request sequences to prove that every checked eviction or default fallback preserves cache structural invariants and satisfies $\emph{Spec}$.

For \emph{necessity}, {\sys} ensures that \emph{check} never rejects a valid decision by proving in Lean that every rejected decision, if executed directly without fallback, violates \emph{Spec} in some reachable state where the policy sees the same inputs.
Specifically, Lean holds the policy's metadata inputs fixed (so the policy still emits that decision) and constructs reachable underlying data or concurrency (such as GPU tensor values or reader pins) under which executing the decision breaks \emph{Spec}.
Conversely, if \emph{check} were overly strict, such as rejecting all decisions or forbidding KV-block replication across GPUs, a rejected decision would satisfy \emph{Spec} in every such state, causing the proof to fail.
Once proven, Lean compiles \emph{check} directly to C for the host mechanism to invoke online (\autoref{sec:impl}).

\subsection{Safety: A Sandbox Tailored for Policy Execution}
\label{sec:design:safety}

\begin{figure}[t]
  \centering
  \includegraphics[width=\linewidth]{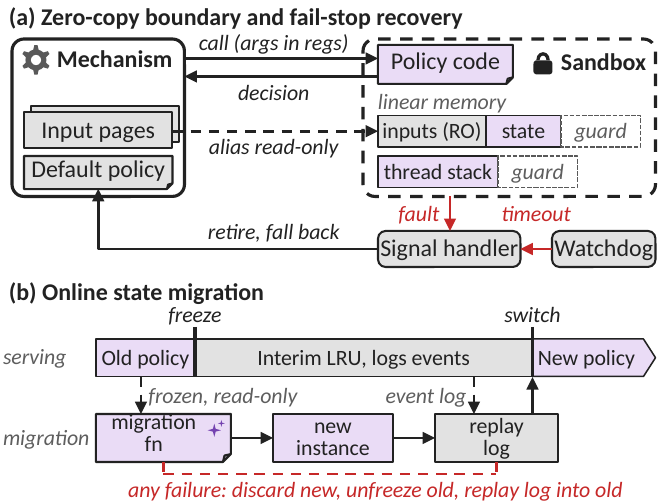}
  \vspace{-20pt}
  \caption{Key runtime mechanisms in {\sys}.
  (a) Zero-copy sandbox boundary and fail-stop trap recovery (\autoref{sec:design:safety}).
  (b) Online state migration across serving and migration timelines (\autoref{sec:design:effectiveness}).}
  \Description{Two-part mechanism diagram. (a) A mechanism calls sandboxed policy code; input pages are aliased read-only into linear memory next to policy state and guard pages, and faults or watchdog timeouts reach a signal handler that retires the instance so the mechanism falls back to its default policy. (b) A serving timeline shows the old policy, an interim LRU that logs events while the old policy is frozen, and the new policy after the switch. Below it, the frozen state flows read-only through an LLM-generated migration function into a new instance, which replays the event log before the switch; any failure discards the new instance, unfreezes the old policy, and replays the event log into it.}
  \label{fig:design-mechanisms}
  \vspace{-10pt}
\end{figure}

Decision checking guarantees legality after a policy returns (\autoref{sec:design:legality}), whereas safety must contain unreviewed policy code during the call itself (\autoref{sec:motivation:risk}) at low runtime overhead (\autoref{sec:insight:safety}).
Targeting buggy or reward-hacking code rather than a malicious adversary, {\sys} isolates policies in a WebAssembly~\cite{wasm} sandbox specialized for policy execution (\subfigref{fig:design-mechanisms}{a}).

\textbf{Fault containment and fail-stop recovery.}
First, at load time, {\sys} validates module signatures, caps linear memory against the system's budget, and rejects host or system imports, making every policy call strictly non-reentrant.
Second, at runtime, each instance addresses only its own 32-bit linear memory and a dedicated per-thread stack bounded by unmapped guard pages, with no host pointers exposed, turning out-of-bounds accesses and stack overflows into hardware page faults.
Third, a background watchdog signals calls exceeding their time budget, and a unified signal handler catches sandbox guard-page faults, arithmetic or indirect-call traps, and timeouts while forwarding non-sandbox signals.
Because calls are non-reentrant and a default policy is always available, the handler rewrites the signal context to simply restore the thread's single saved entry state, retires the faulted instance, and returns failure to trigger fallback.

\textbf{Per-call overhead optimizations.}
General WASM runtimes tax short policy calls with load-time JIT compilation, per-branch instruction counters, nested call frames, per-call signal-mask system calls, and buffer copies.
Because candidates are synthesized off the critical path and online calls only need hang detection, {\sys} compiles modules ahead of time without inline counters, tracking timeouts via a per-call sequence increment read by the watchdog.
Because non-reentrant calls need only one recovery slot per thread rather than nested frames, and traps unwind by rewriting the signal context instead of issuing per-call signal-mask system calls, {\sys}'s entry and exit trampoline only switches stacks, saves callee-saved registers, and updates that single thread-local slot, cutting trampoline cost from 35.4 cycles in Wasmtime~\cite{wasmtime} to 6.7 cycles.
Across the boundary, scalars pass in CPU registers, large mechanism inputs map into linear memory as read-only OS pages (\subfigref{fig:design-mechanisms}{a}), and large outputs are read in place after range checks.

\subsection{Effectiveness: Online Evolution and State Migration}
\label{sec:design:effectiveness}

With correctness enforced, {\sys} sustains performance off the critical path (\autoref{fig:design-overview}) via comparative monitoring~\circled{3}, policy search and selection~\circled{4}, and online state migration~\circled{5}.

\textbf{Comparative monitoring.}
{\sys} monitors the online policy against a set of \emph{reference policies} rather than tracking its raw metric alone, because shifting workloads can mask relative degradation behind a steady metric or depress all policies alike.
For instance, across eight days on Twitter cluster~7~\cite{twittercache}, a generated policy's daily hit ratio stays flat at 81.8--82.8\% while slipping from 1.9 percentage points ahead of tuned LRU to 1.1 behind.
{\sys} seeds this reference set with built-in baselines and adds promoted policies over time, retaining up to $M$ reference policies on spatially hashed miniature caches~\cite{minisims} in CacheLib while tracking step times and mask statistics over a sliding window in CP.
{\sys} triggers search whenever any reference policy overtakes the online policy's lead, or when the input distribution shifts, such as document-length changes in CP.

\textbf{Policy search and selection.}
When triggered, {\sys} runs $K$ parallel evolutionary chains, providing past winning policies in the prompt so the LLM can either adapt an earlier design or synthesize new policy code.
For each candidate, {\sys} runs fast compile and interface checks and evaluates valid code under fixed memory and latency budgets via sampled trace replay in CacheLib or live microbatch trials in CP.
Rather than returning a single overall score, the evaluator reports where the candidate gained or lost performance, such as hit-ratio changes across access patterns in CacheLib or per-GPU compute and communication bottlenecks in CP (\autoref{sec:casestudies}).
Once the chains plateau, {\sys} validates the top candidate on fresh inputs outside the search window, promoting it into the reference set only if it still beats the online policy to prevent overfitting and unprofitable switches.

\textbf{Online state migration.}
In stateful policies, {\sys} avoids the cold-start cliff via \emph{state migration}, where an LLM-generated migration function translates the old policy's state into the new policy's state.
Warming a new policy from empty state in the background would still delay switches by hours (\autoref{sec:insight:effect}), and pre-defined shared metadata cannot accommodate arbitrary generated structures.
Seeing both the old and candidate policies during search, the LLM instead jointly evolves the candidate and migration function by scoring both post-migration and steady-state performance, filtering out lossy migrations so winners start warm.

At switch time, {\sys} executes state migration transactionally without stalling live traffic (\subfigref{fig:design-mechanisms}{b}).
It freezes the old policy while the default policy temporarily serves and logs interim requests, maps the frozen memory read-only into a migration sandbox, and runs the migration function to populate the new instance.
Because in-memory migration finishes quickly, {\sys} rapidly replays the resulting short log in the background, briefly acquiring the policy lock only to drain the tail and switch.
If migration or replay faults or times out, {\sys} discards the new instance, unfreezes the old policy, and replays the interim log into it.
Even if migration silently produces corrupt policy state, the sandbox and decision checker still guarantee correctness after switching.

\section{Case Studies}
\label{sec:casestudies}
We instantiate {\sys} at opposite ends of the policy design space, covering stateful eviction in CacheLib and stateless Context Parallel (CP) planning in Megatron-LM.
For each system, we present its runtime integration, verified decision checker, and an end-to-end evolved policy.

\subsection{Case 1: Stateful Eviction in CacheLib}
\label{sec:case:cachelib}

\textbf{System integration.}
{\sys} keeps slab pools, the global hash index, and reader reference counts in CacheLib, isolating only eviction metadata in one sandboxed policy per size class and charging its memory to the cache pool (\autoref{sec:bg:cache}).
Because sandboxed code cannot dereference host pointers, the host and the policy exchange 32-bit integer handles in registers without copying keys or values.
On insertion (\texttt{on\_add}), the host passes the item's slab-and-slot \texttt{host\_id} to the policy, which stores it in a new sandbox node and returns the node's offset (\texttt{node\_id}) for the host's item header.
On hits and removals (\texttt{on\_access}, \texttt{on\_remove}), the host passes this \texttt{node\_id} back so the policy updates that node directly.
On eviction (\texttt{pick\_victim}), the policy selects a node and returns its stored \texttt{host\_id} for the host to reclaim the slot.
CacheLib maintains no backup LRU list on normal requests, rebuilding the LRU queue from existing item-header timestamps only when falling back.
Off the critical path (\autoref{sec:design:effectiveness}), a dedicated cluster node samples 10\% of keys into miniature caches~\cite{minisims} running the online and reference policies to trigger search on a 1\,h lag or sharp hit-ratio drop, and switches via snapshot migration of queue and frequency state plus interim replay.

\textbf{Verified decision checker.}
We model CacheLib's slab allocator, in-place reuse, cross-class overwrites, reader handles, bounded eviction retries, and timestamp-rebuilt LRU fallback in Lean~4 (Appendix~\ref{app:cachelib}).
Using step induction, we prove our eviction checker sufficient and necessary across arbitrary cache sizes, retry caps, and request sequences.
Our specification requires safe slot reuse without corrupting memory or active readers, alongside a one-to-one hash index over live fitting slots.
It also requires \texttt{get} to return a miss or the latest written value, and \texttt{set} under retry cap $R$ to succeed whenever a valid target class has an unpinned slot and fewer than $R$ reader-held live items.
When a candidate slot is temporarily held by a reader, CacheLib retries \texttt{pick\_victim} up to $B$ times, where $B$ is the smaller of $R$ and the class's live item count, and falls back to the rebuilt LRU list with a fresh retry budget upon rejection.
On each attempt, the proven checker verifies that \texttt{host\_id} names a live resident item in the requesting size class, and within budget $B$, neither returns empty nor repeats an already-tried item.
Otherwise, a wasted attempt can exhaust the $B$-try budget on reader-held items even if remaining retries choose optimally.
Proving the same-class check uncovered a critical vulnerability in our initial integration, where all size classes share one \texttt{host\_id} space.
Without that check, score-driven LLM search can reward-hack higher hit ratios by naming victims from another size class to keep its own hot items resident, overflowing a smaller class's slot.
Conversely, proving necessity exposed an overly strict rule in our initial hand-written checker that unconditionally forbade returning empty for any non-empty class, falsely rejecting 100\% of search candidates whenever all resident items were held by active readers (\autoref{sec:eval:recovery}).

\begin{figure}[t]
  \centering
  \includegraphics[width=\linewidth]{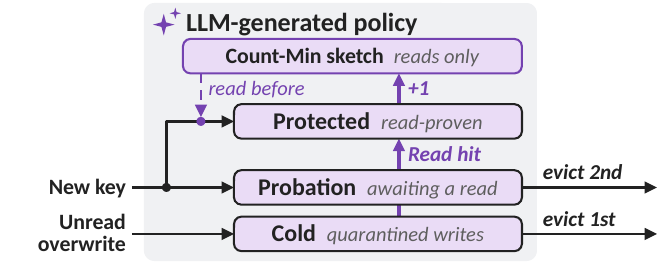}
   \vspace{-10pt}
  \caption{Evolved CacheLib policy on Twitter cluster~50.
  A read-only Count-Min sketch and three queues promote items strictly on reads while evicting unread overwrites first.}
  \Description{Simplified diagram of the evolved cache policy. Unread overwrites enter the Cold queue and are evicted first. New keys enter the Probation queue awaiting a read (and are evicted second if unread), or enter Protected directly if seen in the read-only Count-Min sketch. Only a Read hit (from either Probation or Cold) promotes an item to Protected and increments the Count-Min sketch.}
  \vspace{-15pt}
  \label{fig:case-cachelib-policy}
\end{figure}

\textbf{End-to-end evolved policy.}
On Twitter cluster~50~\cite{twittercache}, writes form 48\% of requests and 43.6\% of consecutive same-key writes have no intervening read; because every overwrite triggers an admission event, policies like TinyLFU that count admissions mistake repeatedly overwritten, never-read keys for hot items.
{\sys}'s evolved policy solves this by decoupling write rate from read utility, promoting items strictly on read hits while keeping unread overwrites at the eviction tail (\autoref{fig:case-cachelib-policy}).
New objects wait in a probation queue, and only a read hit moves an object to the protected queue, while overwriting an object that was never read sends the new version to a cold queue that is evicted first.
To let returning keys that were read before skip probation, a Count-Min sketch~\cite{countmin} counts read hits only and periodically halves its counters in one sweep to decay stale counts.
However, because this sweep loops over two million counters, eBPF verifiers~\cite{cacheext} reject the policy for exceeding instruction and unrolling limits.
In {\sys}, the policy raises test hit ratio from 65.53\% for tuned TinyLFU to 68.57\% (+3.04\,pp), while state migration raises first-hour post-switch hit ratio by 1.47\,pp over unmigrated state.

\subsection{Case 2: Stateless CP Load Balance in Training}
\label{sec:case:cp}

\textbf{System integration.}
Before each CP step (\autoref{sec:bg:cp}), rank~0 runs a stateless planner in a CPU sandbox to emit the block placement across $P$ GPUs and a $P_q \times P_{kv}$ tile-assignment table.
Because planning operates on coarse blocks rather than $O(S^2)$ token pairs, megabyte-scale inputs and outputs cross between CPU and GPU at negligible cost.
Scalar parameters and document boundaries pass on the host, per-tile active-work grids map read-only into sandbox memory, and rank~0 checks the returned plan on the CPU before copying it to the GPU for NCCL broadcast.
Off the critical path, {\sys} drives search with the mask rule's source code, sampled document lengths, and live GPU timings, switching statelessly between steps.

\textbf{Verified decision checker.}
We model CP's block exchange, masked kernels, $\mathrm{LSE}$ merging, and Contiguous fallback in Lean~4, and prove our plan checker sufficient and necessary across all GPU counts, sequence lengths, and attention masks (Appendix~\ref{app:cp}).
Our specification requires distributed forward outputs and backward $\mathrm{LSE}$ statistics to match single-GPU execution under exact arithmetic across all valid input tensors.
Before broadcast, the proven checker enforces \emph{placement coverage} (each query block maps to a valid home GPU and every block needed by an assigned tile resides on some GPU) and \emph{compute uniqueness} (every non-empty tile maps to one rank in $[0, P)$).
Sufficiency follows because placement coverage and compute uniqueness evaluate each unmasked token pair $(q, k)$ once, and associative, commutative $\mathrm{LSE}$ merging matches the single-GPU sums.
Checking backward $\mathrm{LSE}$ is critical, as duplicating a tile row across GPUs leaves normalized forward outputs unchanged while silently corrupting backward gradients.
For necessity, under the same mask input, executing any rejected plan directly either fails block exchange or output merge, or miscomputes forward outputs or backward $\mathrm{LSE}$ on valid input tensors.
The checker therefore rejects no valid plan, admitting optimizations that leave unused KV blocks unplaced or replicate hot attention-sink KV blocks across GPUs.

\begin{figure}[t]
  \centering
  \includegraphics[width=0.85\linewidth]{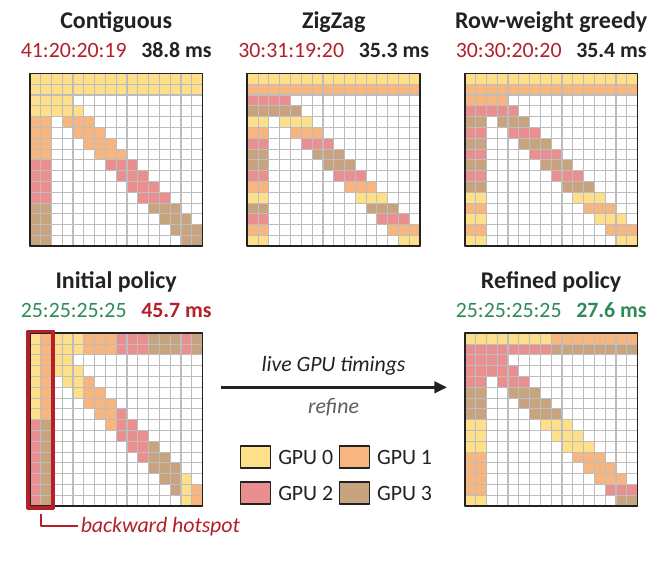}
  \vspace{-10pt}
  \caption{Evolved CP policy on BigBird.
  General heuristics (top) leave compute imbalance, whereas {\sys} refines an initial hotspot-prone plan (bottom left) into a row-striped plan (bottom right).}
  \Description{Tile-assignment grids comparing three baseline heuristics, an initial balanced LLM policy with a global-column backward hotspot, and a refined row-striped LLM policy on BigBird.}
  \vspace{-15pt}
  \label{fig:bigbird-policy}
\end{figure}

\textbf{End-to-end evolved policy.}
On BigBird attention with $P{=}4$ GPUs at 128\,K tokens (\autoref{fig:bigbird-policy}), general baselines leave 33--54\% imbalance across Contiguous at 38.8\,ms, ZigZag at 35.3\,ms, and row-weight greedy at 35.4\,ms.
From the mask rule alone, {\sys}'s initial policy reaches tile balance by assigning each global KV column to one rank, yet slows to 45.7\,ms because FlexAttention's backward \texttt{dK}/\texttt{dV} kernel parallelizes over KV blocks and loops serially over query blocks in that column.
Guided by live GPU timings, the LLM stripes global columns across all ranks by query rows, shrinking each rank's serial \texttt{dK}/\texttt{dV} loop to $1/P$ and cutting latency to 27.6\,ms at 25:25:25:25 balance, $1.28\times$ faster than the best baseline.

\section{Implementation}
\label{sec:impl}
{\sys} comprises 2.3\,K lines of C and x86-64 assembly for the WebAssembly~\cite{wasm} sandbox, 0.7\,K lines of Rust for static validation, a Python search controller, 9.8\,K lines of C++ on CacheLib~\cite{cachelib}, 8.4\,K lines of Python on Megatron-LM~0.16.1~\cite{megatronlm}, and 9.2\,K lines of Lean~4~\cite{lean4}, of which about 1.2--1.3\,K lines per system define the trusted model, specification, and checker.
Candidate C policies compile via Clang~18 to 32-bit WASM, pass the Rust validator, and compile via \texttt{wasm2c}~\cite{wabt} and \texttt{Clang -O3} into native shared libraries.
Each sandbox reserves an 8\,GiB plus 64\,KiB \texttt{mmap} region with unallocated pages marked \texttt{PROT\_NONE}, gives each thread a 1\,MiB stack with a 64\,KiB \texttt{PROT\_NONE} guard page, and handles traps and timeout signals from a 1\,ms-tick watchdog via \texttt{SA\_SIGINFO} by rewriting \texttt{ucontext\_t} for \texttt{sigreturn}.

In CacheLib, we hashes sampled keys with 64-bit FNV-1a, records migration-time events in a lock-free ring buffer, and invokes the Lean-compiled C checker under the size-class mutex.
In Megatron-LM, we build the CP attention library on PyTorch~2.9.1~\cite{pytorch2} and Transformer Engine~2.11.0~\cite{transformerengine} and invoke the Lean-compiled C checker on rank~0's CPU before broadcasting.
We used AI coding agents in implementation.

\section{Evaluation}
\label{sec:eval}
We evaluate {\sys} in CacheLib and Megatron-LM CP across end-to-end performance, legality and safety mechanisms, and online migration and search cost.

\subsection{Experimental Setup}
\label{sec:eval:setup}

\textbf{Model and testbeds.}
{\sys} uses DeepSeek V4.1 Flash~\cite{deepseekv41flash} for policy and migration-function search.
The CacheLib testbed is a server running Ubuntu~24.04 with two 28-core Intel Xeon Gold 6330 processors and 503\,GB of RAM.
The CP testbed is a four-node cluster running CUDA~12.8 and NCCL~2.27.5, where each node has eight NVIDIA H200 GPUs with 900\,GB/s of bidirectional NVLink bandwidth per GPU, 128 CPU cores, and eight 400\,Gb/s Ethernet links with 400\,GB/s of aggregate inter-node bandwidth per direction.

\begin{figure}[t]
  \centering
  \includegraphics[width=0.95\linewidth]{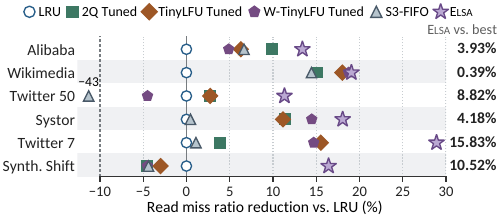}
  \vspace{-10pt}
  \caption{CacheLib read miss-ratio reduction relative to LRU across six fixed workloads.}
  \Description{Ten markers share one horizontal line per trace. LRU lies at zero. ELSA has the largest reduction on all six traces.}
  \vspace{-15pt}
  \label{fig:eval-cache-quality}
\end{figure}

\textbf{CacheLib workloads and domain baselines.}
We replay six CacheLib~\cite{cachelib} traces covering write-heavy social KV caches on Twitter~7 and~50~\cite{twittercache}, read-only CDN traffic on Wikimedia~\cite{wikimediacaching}, phase-shifting block I/O on Alibaba~124~\cite{alibabatraces} and Systor~\cite{systortraces}, and a gradual Twitter~7-to-8 Synthetic Shift.
We evaluate 12 default and grid-tuned configurations of LRU, 2Q~\cite{twoq}, TinyLFU, W-TinyLFU~\cite{tinylfu}, and S3-FIFO~\cite{s3fifo}, taking each trace's strongest configuration as the baseline under a shared memory budget covering policy metadata and runtime.
Fixed-workload runs tune or search on the first half of a stable slice and test on the second half, while online evolution replays full multi-day traces.

\begin{figure*}[t]
  \centering
  \includegraphics[width=\textwidth]{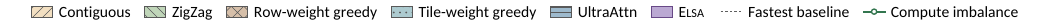}\par
  \nointerlineskip
  \vspace{2pt}
  \noindent
  \begin{minipage}[t]{0.680\textwidth}
    \vspace{0pt}
    \includegraphics[width=\linewidth]{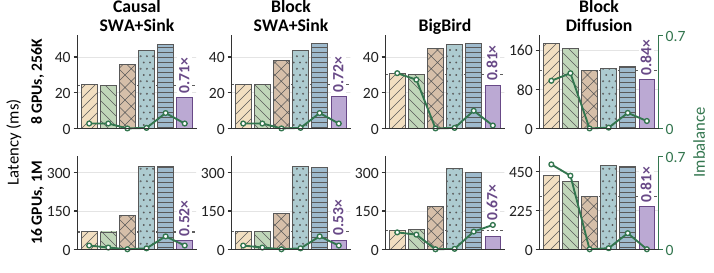}
    \captionsetup{margin=5pt,skip=2pt}
    \caption{CP attention latency and imbalance.}
    \Description{Four columns compare mask families across 8-GPU 256K and 16-GPU 1M rows. ELSA takes 0.52 to 0.84 times the latency of the fastest baseline.}
    \label{fig:eval-micro}
  \end{minipage}%
  \begin{minipage}[t]{0.320\textwidth}
    \vspace{0pt}
    \includegraphics[width=\linewidth]{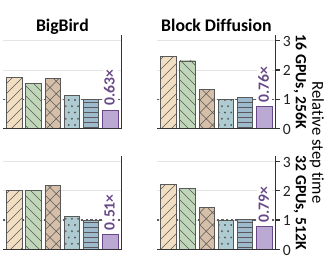}
    \captionsetup{margin=5pt,skip=2pt}
    \caption{Normalized training step time.}
    \Description{Columns compare BigBird and Block Diffusion across 16-GPU 256K and 32-GPU 512K rows. ELSA takes 0.63 and 0.76 times the fastest baseline on 16 GPUs, and 0.51 and 0.79 times on 32 GPUs.}
    \label{fig:eval-e2e}
  \end{minipage}
  \vspace{-10pt}
\end{figure*}

\textbf{CP workloads, model, and domain baselines.}
We evaluate both standalone CP attention microbenchmarks and end-to-end training on GLM-4.7-Flash~\cite{glm47hf}, a Mixture-of-Experts model with 30\,B total and 3\,B active parameters.
End-to-end runs use DP=2, EP=8, and TP=PP=ETP=1, with CP=8 at 256\,K tokens (16 GPUs) and CP=16 at 512\,K (32 GPUs).
Sequences pack power-law documents of 4\,K--1\,M tokens across Causal SWA+Sink~\cite{longformer,streamingllm}, Block SWA+Sink~\cite{llada}, BigBird~\cite{bigbird}, and Block Diffusion~\cite{blockdiffusion,llada2}.
In our shared CP engine in \autoref{sec:impl}, we compare {\sys} against static slicing with Contiguous and ZigZag~\cite{zigzag}, active-work balancing with Row-weight and Tile-weight greedy, and the ILP solver UltraAttn~\cite{ultraattn}.

\subsection{End-to-End Performance}
\label{sec:eval:e2e}
\label{sec:eval:quality}

\subsubsection{Single-Policy Quality}
\label{sec:eval:steady}

\textbf{CacheLib policy quality.}
\autoref{fig:eval-cache-quality} shows that {\sys} outperforms extensively tuned eviction baselines even on fixed workloads, plotting percentage reduction in test read miss ratio over LRU, $(MR_{\mathrm{LRU}} - MR_p) / MR_{\mathrm{LRU}}$, alongside {\sys}'s reduction over each trace's strongest baseline on the right.
{\sys} cuts misses by 0.39--15.83\% over the strongest baseline across all six traces, including 8.82\% on write-heavy Twitter~50 where frequent overwrites mislead standard frequency filters below LRU and 0.39\% over tuned W-TinyLFU on read-only Wikimedia.

\textbf{CP attention micro- and macro-benchmarks.}
\autoref{fig:eval-micro} and \autoref{fig:eval-e2e} show that optimizing against live GPU timings beats static, greedy, and ILP planners, reporting attention latency, compute imbalance (0 is ideal), and step time normalized to each panel's fastest baseline.
{\sys} lowers attention latency to 0.52--0.84$\times$ (8-GPU 256\,K, 16-GPU 1\,M) and speeds up training steps by 1.27--1.94$\times$ (16-GPU 256\,K, 32-GPU 512\,K).
On 16-GPU 1\,M Causal SWA+Sink, Tile-weight greedy nears zero imbalance yet runs >9$\times$ slower from fragmented calls, whereas on BigBird {\sys} trades slight imbalance for regular block scheduling to reach 0.67$\times$ latency.

\begin{figure*}[t]
  \centering
  \includegraphics[width=0.99\textwidth]{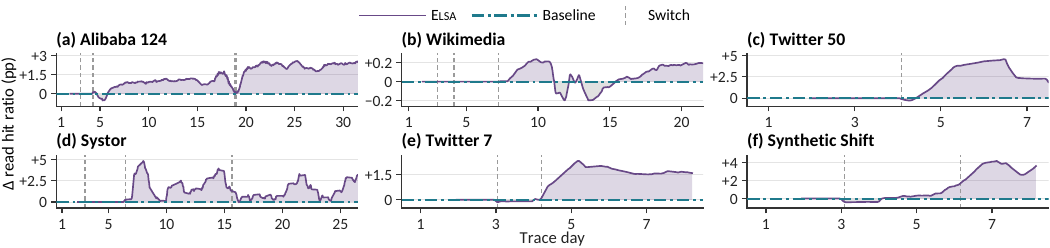}
  \vspace{-10pt}
  \caption{CacheLib read hit-ratio difference over each trace's strongest tuned baseline during multi-day online evolution.}
  \Description{Six panels show the evolution of read hit rate relative to the baseline. The vertical scale varies by trace.}
  \vspace{-10pt}
  \label{fig:eval-replay}
\end{figure*}

\subsubsection{Continuous Online Evolution on Full Workloads}
\label{sec:eval:loop}

\begin{figure}[t]
  \centering
  \includegraphics[width=0.9\linewidth]{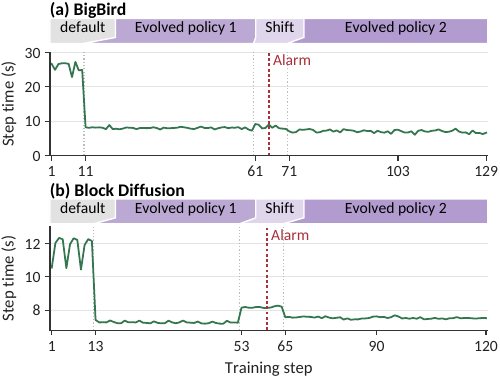}
  \vspace{-10pt}
  \caption{Training step time under workload shifts.}
  \Description{BigBird shifts at displayed step 61, records an alarm at 65 and switches policies at 71. Block Diffusion deploys policies at steps 13 and 65, with a workload shift at 53 and an alarm at 60.}
  \vspace{-10pt}
  \label{fig:eval-trace}
\end{figure}

\textbf{CacheLib multi-day evolution.}
\autoref{fig:eval-replay} shows that online evolution sustains hit-ratio gains across 7-to-31-day replays with real search and validation times, plotting daily gain over each trace's strongest tuned baseline.
{\sys} gains 1.03--1.76\,pp across all five shifting traces and +0.05\,pp on stable Wikimedia.
On Alibaba~124 (\subfigref{fig:eval-replay}{a}), when drift erodes the initial lead to zero on day~19, {\sys} alarms and switches to a new policy widening the daily lead to 1.9--2.7\,pp.

\textbf{CP dynamic distribution evolution.}
\autoref{fig:eval-trace} shows that asynchronous synthesis keeps 16-GPU 256\,K training resilient under mid-run document-length shifts.
On BigBird (\subfigref{fig:eval-trace}{a}), \emph{Evolved policy~1} cuts step time from 26\,s to 8.0\,s, and after a shift alarms, \emph{Evolved policy~2} deploys within ten steps at 7.0\,s.
On Block Diffusion (\subfigref{fig:eval-trace}{b}), \emph{Evolved policy~1} lowers step time from 11.7\,s to 7.27\,s; after a power-law-to-normal shift raises it to 8.18\,s, \emph{Evolved policy~2} deploys within five steps to restore 7.54\,s.

\subsection{Legality and Safety}
\label{sec:eval:assurance}
\label{sec:eval:faults}
\label{sec:eval:overhead}

\subsubsection{Comparison with Per-Policy Proofs and eBPF}
\label{sec:eval:perpolicy}

\begin{figure}[t]
  \centering
  \includegraphics[width=0.92\linewidth]{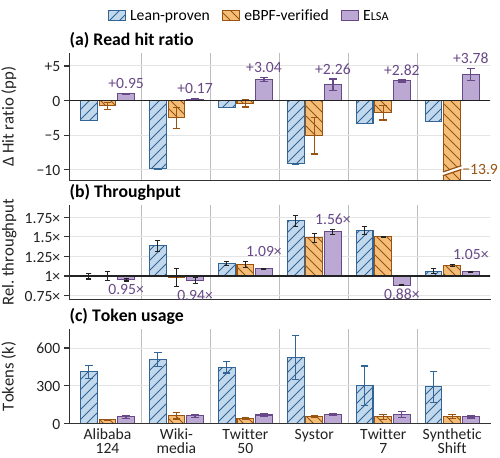}
  \vspace{-10pt}
  \caption{CacheLib policy quality, throughput, and search tokens against Lean proofs and eBPF verification.}
  \Description{ELSA improves read hit ratio on all six traces. The bottom panel compares token use per candidate for all six traces.}
  \vspace{-15pt}
  \label{fig:eval-cache-verification}
\end{figure}

\autoref{fig:eval-cache-verification} shows that mechanism-level checking outperforms per-policy verification, comparing {\sys} against \emph{Lean-proven} (LLM-generated Lean~4 policies and proofs) and \emph{eBPF-verified} (PREVAIL~\cite{prevail} in \texttt{bpftime}~\cite{bpftime}) over three searches per trace.
Because proof search fails on complex loop invariants and eBPF rejects large scans and CP's floating-point 2D loops, 0/18 Lean and 7/18 eBPF searches beat the baseline on training traffic despite Lean using 4.3--8.6$\times$ more tokens per candidate (\subfigref{fig:eval-cache-verification}{c}).
On test traffic, {\sys} gains 0.17--3.78\,pp at 0.88--1.56$\times$ baseline throughput, while both baselines fall below zero on every trace (losing up to 13.9\,pp, with high Systor throughput only from trivial fallback code).

\subsubsection{Sandbox Overhead and Fault Containment}
\label{sec:eval:sandbox}

\begin{figure}[t]
  \centering
  \includegraphics[width=0.92\linewidth]{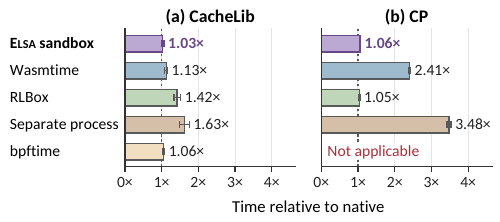}
  \vspace{-12pt}
  \caption{Sandbox execution overhead.}
  \Description{Two horizontal bar charts showing ELSA sandbox at 1.03x in CacheLib and 1.06x in CP.}
  \vspace{-15pt}
  \label{fig:eval-isolation}
\end{figure}

\autoref{fig:eval-isolation} shows that specializing WASM for non-reentrant, zero-copy policy calls delivers near-native speed with complete fault containment, measuring built-in policy time relative to native C across six CacheLib traces and four CP masks, where \texttt{bpftime} is inapplicable to CP due to eBPF's floating-point and loop limits.
The {\sys} sandbox runs at 1.03$\times$ native time in CacheLib and 1.06$\times$ in CP, substantially faster than Wasmtime~\cite{wasmtime} at 1.13$\times$ and 2.41$\times$, RLBox~\cite{rlbox} at 1.42$\times$ in CacheLib, and separate processes at up to 3.48$\times$.
Although RLBox in CP and \texttt{bpftime} in CacheLib approach native speed at 1.05--1.06$\times$, injecting six classes of out-of-bounds, stack-overflow, type, import, allocation, and infinite-loop faults shows that only the {\sys} sandbox enforces policy-level memory caps and recovers from infinite loops.

\subsubsection{Decision Checking and Online Fault Recovery}
\label{sec:eval:recovery}

\begin{figure}[t]
  \centering
  \includegraphics[width=0.92\linewidth]{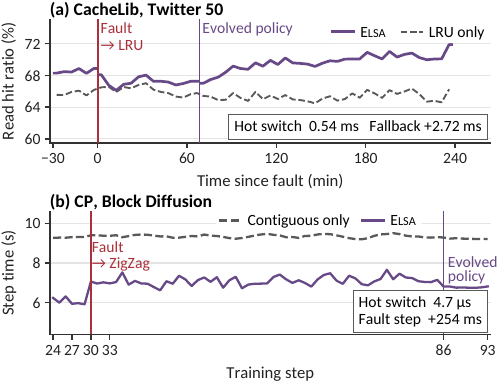}
  \vspace{-10pt}
  \caption{Online fault recovery in CacheLib and CP.}
  \Description{The affected CacheLib class has median lock holds of 2.72 and 0.54 ms. The CP fault step takes 254 ms longer than the stored-baseline control.}
  \vspace{-10pt}
  \label{fig:eval-recovery}
\end{figure}

\textbf{Decision checker interception and overhead.}
Injecting corrupted outputs across 1- and 16-thread CacheLib replays and CP steps confirms 100\% interception at minimal cost.
Our Lean-compiled C checkers block all 306/306 corrupted victim IDs (bit-flipped, out-of-range, cross-class, stale) and all 12,000/12,000 corrupted tile tables and 28,000/28,000 joint plans with zero false rejections, taking 1.54\,ns in CacheLib and 21\,ms on Rank-0 CPU at 256\,K for CP (<1.0\% overhead).
In contrast, our initial hand-written CacheLib checker let illegal outputs slip through on 2.13\% of search-candidate decisions and rejected 100\% of candidates whenever all resident items were held by active readers due to an unconditional non-empty rule.
Per-check latency remains minimal: just 1.54~ns in CacheLib and, even at 256K, only 21~ms on Rank-0 CPU for CP (<1.0\% overhead).

\textbf{Online fault recovery.}
\autoref{fig:eval-recovery} shows that fail-stop recovery confines live faults to brief pauses before {\sys} installs a replacement.
On Twitter~50 (\subfigref{fig:eval-recovery}{a}), the faulting class falls back to LRU in 2.72\,ms while other classes keep aggregate hit ratio above LRU until a 0.54\,ms hot switch restores >70\%.
On Block Diffusion (\subfigref{fig:eval-recovery}{b}), a step-30 fault adds 254\,ms and falls back to ZigZag (7.0\,s vs. 9.3\,s for Contiguous) before a 4.7\,$\mu$s switch at step~86 installs a new policy at 6.8\,s.

\subsection{Online State Migration and Search Cost}
\label{sec:eval:mech}
\label{sec:eval:cost}

\begin{figure}[t]
  \centering
  \includegraphics[width=0.92\linewidth]{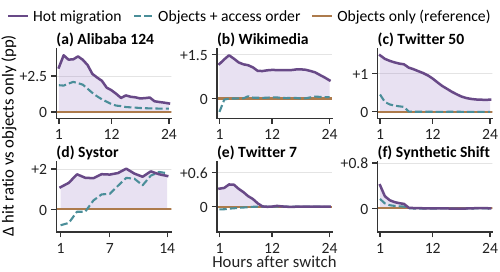}
  \vspace{-10pt}
  \caption{First-day CacheLib hit-ratio gain over \emph{Objects only}.}
  \Description{Six line charts comparing Objects + access order and LLM-generated Hot migration against Objects only at zero during the first day after switching, through hour 14 on Systor.}
  \vspace{-10pt}
  \label{fig:eval-handoff}
\end{figure}

\autoref{fig:eval-handoff} shows that co-evolved migration eliminates multi-hour cold-start cliffs with sub-millisecond pauses, plotting first-day hit-ratio gain over \emph{Objects only} (no metadata) against \emph{Objects + access order} (host timestamps).
\emph{Hot migration} raises hour-1 hit ratio by 0.32--3.10\,pp across all six traces (+3.95\,pp peak on Alibaba~124) and stays 0.31--1.66\,pp ahead at window end on the four slower-warming traces, whereas \emph{Objects + access order} drops 0.46--0.78\,pp in hour~1 on Wikimedia and Systor because recency order cannot rebuild frequency sketches or multi-tier queues; 16-thread migration keeps median final lock holds within 0.98\,ms.

Finally, shift-triggered search incurs minimal cost across all 18 CacheLib sessions and four CP masks, taking a median of 0.4\,h and 0.37\,M tokens across six candidates in CacheLib (>99\% prompt-cache hits) and 6.3\,min of LLM inference across 21 single-microbatch trials overlapped with training on 7-round BigBird CP.

\section{Discussion}
\label{sec:discussion}
\textbf{Scope and limitations of checking decisions over code.}
Checking returned decisions instead of policy code (\autoref{sec:insight}) applies whenever a mechanism provides a trusted default policy and can validate a decision from mechanism state at a small fraction of execution cost.
This covers one-step equivalence (CP), inductive mechanism-state invariants (CacheLib), and bounded liveness or fairness (such as starvation bounds) via stateful checkers maintaining a slack invariant recoverable by the default policy.
Two classes of requirements fall outside this scope and still require static verification.
First, for raw compute code such as GPU kernels, validating an output tensor costs nearly as much as recomputing it, erasing any runtime speedup.
Second, because the checker treats the policy as a black box, it checks only whether the returned decision is valid, not whether the code read another tenant's private data to choose it, which instead requires static analysis or input isolation.

\textbf{Trust assumptions and adaptation timescale.}
{\sys} excludes all generated policy and migration code from the trusted computing base, trusting only the host mechanism, sandbox runtime, Lean~4 kernel, and that the formal mechanism model matches host execution assuming every policy output is checked atomically before execution (Appendix~\ref{app:tcb}).
Off the critical path, synthesizing and validating a new policy takes minutes to tens of minutes (\autoref{sec:eval:cost}), suiting sustained workload shifts rather than sub-minute oscillations.
Under rapid fluctuations, monitoring windows and fresh-traffic validation damp search thrashing while seeding search with past winners accelerates adaptation to recurring regimes.

\section{Related Work}
\label{sec:related}
\textbf{Extensible runtimes, sandboxing, and verification.}
Kernel and user-space policy frameworks such as cache\_ext~\cite{cacheext}, sched\_ext~\cite{schedext}, Syrup~\cite{syrup}, KFlex~\cite{kflex}, and ghOSt~\cite{ghost} run custom policies behind narrow hooks, but target static human-written code, discard private state on reload, and rely on static bytecode verifiers or unverified host checks (\autoref{sec:challenges}).
User-space sandboxes including Wasmtime~\cite{wasm,wasmtime}, RLBox~\cite{rlbox,wasmtransitions}, and bpftime~\cite{bpftime} either add per-call and copy overhead or omit deterministic loop and memory-cap recovery, while per-candidate provers and neural verifiers~\cite{alphaverus,autoverus,whirl} restrict search expressiveness (\autoref{sec:motivation:assurance}) and static kernel verifiers remain prone to bugs~\cite{sev}.
{\sys} instead combines non-reentrant zero-copy WASM isolation, a per-mechanism checker proved sufficient and necessary once, and online state migration.

\textbf{LLM-driven and learned optimization.}
Offline LLM search systems such as FunSearch~\cite{funsearch}, AlphaEvolve~\cite{alphaevolve}, and ADRS~\cite{adrs} (\autoref{sec:motivation}, alongside~\cite{opro,eureka}) and code autotuners~\cite{opentuner,tvm,ansor,kernelbench,aicudaengineer,gptuner} ship static artifacts gated by finite tests or human review, whereas {\sys} evolves policies continuously online.
Load-time verifiers for LLM-generated eBPF such as KEN~\cite{ken} and PolicySmith~\cite{policysmith} inherit eBPF's expressiveness limits and lack stateful switching, while online RL and bandit policies such as Pensieve~\cite{pensieve}, Decima~\cite{decima}, and Darwin~\cite{darwin} tune weights within a fixed template rather than synthesizing new algorithms and data structures.

\textbf{Adaptive caching and CP scheduling.}
Adaptive caches such as ARC~\cite{arc}, LeCaR~\cite{lecar}, and CACHEUS~\cite{cacheus} reweight fixed human-written experts (\autoref{sec:insight:effect}), while SOPA~\cite{sopa} switches preset plugins via host recency replay, losing custom frequency and queue state that {\sys} migrates online (using miniature caches~\cite{minisims} only for drift detection).
Prior CP planners either hand-craft layouts for one mask family~\cite{ringattention,zigzag,stripedattention,distflashattn,wlbllm} or optimize static cost models as in UltraAttn and DCP~\cite{ultraattn,dcp} (\autoref{sec:bg:cp}), whereas {\sys} synthesizes planners directly against live GPU timings.

\section{Conclusion}
\label{sec:conclusion}
{\sys} enables LLMs to evolve system policies continuously online with no human in the loop, outperforming tuned domain baselines across CacheLib and Megatron-LM CP under live workload drift at near-native overhead.
Future work includes stateful checkers for bounded-horizon fairness and automated conformance checking between mechanism models and host implementations.

\bibliographystyle{plain}
\bibliography{refs}

\appendix

\section{Formal Verification of Decision Checkers}
\label{app:formal}

This appendix details the mechanism models, end-to-end correctness specifications, checker predicates, and sufficiency-and-necessity proofs verified in Lean~4 (v4.35.0) for CacheLib (Appendix~\ref{app:cachelib}) and Megatron-LM CP (Appendix~\ref{app:cp}), followed by our trusted computing base (TCB) and modeling assumptions (Appendix~\ref{app:tcb}).
All proofs rely solely on Lean's core library with zero external dependencies, zero \texttt{sorry} or \texttt{native\_decide} shortcuts, and only Lean's three standard axioms (\texttt{propext}, \texttt{Classical.choice}, and \texttt{Quot.sound}), passing independent kernel replay from scratch via \texttt{leanchecker --fresh}.

\subsection{Stateful Eviction Checker in CacheLib}
\label{app:cachelib}

\textbf{Decoupled physical cache model.}
To prevent a tautological proof where the specification merely restates the checker's rules, our Lean model decouples physical slab memory and key-value lookups from the eviction container's tracked membership.
A well-formed pool configuration $P$ specifies a retry cap $R = P.\mathsf{maxTries} > 0$ (CacheLib's \texttt{evictionSearchTries}, $R = 50$ by default) and partitions non-null 32-bit \texttt{host\_id} slot handles across $C$ disjoint size classes, with physical slab ownership given by $\mathsf{ownerOf}_P(x) \in \mathsf{Option}\ \mathbb{N}$.
Physical cache memory $m = (\mathsf{slots}, \mathsf{index})$ maps each occupied slot $x$ to an entry $\langle k, v, \mathsf{live}\rangle$ (where $\mathsf{live}=\mathsf{false}$ marks unindexed slots still held by concurrent readers) and maps each indexed key $k$ to its slot handle.
Crucially, physical lookup $\mathsf{cacheRead}(m, q)$ follows $\mathsf{index}(q)$ and returns the slot's value directly without re-checking key equality.
Physical eviction via \texttt{applyVictim} checks only slab class ownership ($\mathsf{ownerOf}_P(x) = \mathsf{some}\ c$), slot liveness ($\mathsf{live} = \mathsf{true}$), and the external reader-pin mask $\mathsf{pinned}(x)$ (returning \texttt{.memErr}, \texttt{.busy}, or \texttt{.ok}) without reading the container's member list $\mathsf{mem}$.

\textbf{End-to-end specification and checker predicates.}
Every \texttt{get}, \texttt{set}, and \texttt{del} step is specified purely over user-observable key-value behavior relative to a ground-truth latest-value map $\mathsf{lat}$.
Specifically, \texttt{CacheStepSpec} requires three properties on every step outcome.
\begin{itemize}
\item \textbf{P1 (Read correctness).} Execution never returns $\mathsf{.memErr}$, and for all keys $q$, $\mathsf{cacheRead}(m', q)$ returns $\mathsf{.miss}$ or $\mathsf{.hit}\ v$ matching the latest admitted value $\mathsf{lat}'(q) = \mathsf{some}\ v$.
\item \textbf{P2 (Memory, index, and reader safety).} The global hash index forms a class-consistent bijection with all $\mathsf{live}=\mathsf{true}$ slots (\texttt{CacheMemWF}), and every pinned slot ($\mathsf{pinned}(x)=\mathsf{true}$) retains its exact $(k, v)$ bytes across \texttt{set} and \texttt{del} (\texttt{SpecReaderSafe}).
\item \textbf{P3 (Write liveness).} Any $\texttt{set}(k, v, c)$ targeting a valid class $c < C$ that has at least one unpinned slot ($\exists y \in \mathsf{classSlots}_P(c),\ \mathsf{pinned}(y) = \mathsf{false}$) and fewer than $R$ reader-pinned live slots succeeds and immediately yields $\mathsf{cacheRead}(m', k) = \mathsf{.hit}\ v$.
\end{itemize}

When $\texttt{set}(k, v, c)$ finds no free slot (after reclaiming unpinned $\mathsf{live}=\mathsf{false}$ slots and detaching any prior version of $k$ so $m.\mathsf{index}(k) = \mathsf{none}$), the mechanism polls $\texttt{pick\_victim}$ across up to the active budget $B = \min(R, |\mathsf{mem}|)$ tries, accumulating previously tried busy candidates in $\mathsf{prev}$.
For each candidate $a \in \mathsf{Option\ UInt32}$, the checker $\mathsf{reject}_R(\mathsf{mem}, \mathsf{prev}, a)$ (compiled to an $O(B)$ C entry point via \texttt{@[export]} and proven equivalent over scalar class size and host-checked membership flags in \texttt{rejectC\_\allowbreak eq\_\allowbreak rejectR}) enforces three rules and permanently switches class $c$ to a built-in fallback LRU $L$ upon any violation or sandbox trap, resetting the retry counter to a fresh budget $B$ from rank $0$ so prior policy tries cannot starve fallback liveness.
\begin{itemize}
\item \textbf{K1 (Non-empty within budget).} While $|\mathsf{prev}| < B$, the candidate must not be empty ($a \neq \mathsf{none}$).
\item \textbf{K2 (Same-class live membership).} If $a = \mathsf{some}\ x$, then $x$ must belong to class $c$'s live resident set $\mathsf{mem}$.
\item \textbf{K3 (Non-repetition within budget).} While $|\mathsf{prev}| < B$, a candidate $a = \mathsf{some}\ x$ must satisfy $\mathsf{some}\ x \notin \mathsf{prev}$.
\end{itemize}

\textbf{Sufficiency and pigeonhole necessity.}
Assuming only that the fallback policy $L$ tracks class membership and enumerates distinct members across ranks $0 \dots |\mathsf{mem}|-1$ (\texttt{LruOK}, instantiated via a verified list LRU in \texttt{listLru\_ok}), Lean proves end-to-end sufficiency (\texttt{cacheCheckedSound}) across all retry caps $R > 0$ by step induction.
The inductive invariant \texttt{CacheInv} couples $\mathsf{lat}$, $\mathsf{index}$, $\mathsf{slots}$, per-class $\mathsf{mem}$, and fallback state across arbitrary multi-class \texttt{get}, \texttt{set}, and \texttt{del} traces, arbitrary concurrent $\mathsf{pinned}$ masks, and arbitrary adversarial policy outputs.

To rule out overly strict rules, Lean proves pointwise exactness within the shared mechanism budget $B = \min(R, |\mathsf{mem}|)$ (\texttt{cacheExactInBudget}) on bare execution $\mathsf{bareSetAt}$ without fallback, directly against the full post-eviction specification $\mathsf{BareSetSpec}(P, m, \mathsf{lat}, k, v, \mathsf{pinned}, \mathsf{out})$ (requiring $\mathsf{out} = \mathsf{.ok}\ m'$ together with P1 across all keys, \texttt{CacheMemWF}, \texttt{SpecReaderSafe}, and $\mathsf{cacheRead}(m', k) = \mathsf{.hit}\ v$).
Because the mechanism itself caps polling at $B = \min(R, |\mathsf{mem}|)$, every online policy call satisfies $|\mathsf{prev}| < B$ and shares the exact remaining retry budget $r_{\mathrm{rem}} = B - |\mathsf{prev}| - 1$ across both $|\mathsf{mem}| \ge R$ and $|\mathsf{mem}| < R$.
For any full-class eviction state $(m, \mathsf{lat}, \mathsf{mem})$ with $m.\mathsf{index}(k) = \mathsf{none}$ (\texttt{FullClassState}, proven reachable in \texttt{reachable\_\allowbreak fullClassState}) and duplicate-free busy prefix $\mathsf{prev}$ of live members with $|\mathsf{prev}| < B$, let $\mathcal{V}_R(P, c, m, \mathsf{mem}, \mathsf{prev})$ denote all valid reader-pin masks (\texttt{ValidPinFor}) consistent with $\mathsf{prev}$ and draining slots that pin fewer than $B$ live slots in $\mathsf{mem}$.
Lean proves the following equivalence.
\begin{align*}
  &\neg\mathsf{reject}_R(\mathsf{mem}, \mathsf{prev}, a) \iff \exists\,\mathsf{rest}, \\
  &\quad\forall\,\mathsf{pinned} \in \mathcal{V}_R(P, c, m, \mathsf{mem}, \mathsf{prev}), \\
  &\quad\mathsf{BareSetSpec}\bigl(P, m, \mathsf{lat}, k, v, \mathsf{pinned}, \\
  &\qquad\mathsf{bareSetAt}(r_{\mathrm{rem}}, a, \mathsf{rest}, \mathsf{pinned})\bigr)
\end{align*}
In the forward direction ($\Rightarrow$), any accepted candidate $a = \mathsf{some}\ x$ lies in $\mathsf{mem}$ outside $\mathsf{prev}$, so taking $r_{\mathrm{rem}}$ distinct members of $\mathsf{mem}$ outside $\{x\}$ and $\mathsf{prev}$ probes $B$ distinct live slots in total.
Because masks in $\mathcal{V}_R$ pin fewer than $B$ live slots, finite pigeonhole guarantees an unpinned eviction that satisfies $\mathsf{BareSetSpec}$, falsifying any stricter checker (such as \texttt{assert false} or requiring \texttt{bookmark == node\_id}).
In the reverse direction ($\Leftarrow$, contrapositive necessity), if $\mathsf{reject}_R$ holds, then even under an omniscient continuation $\mathsf{rest}$, violating K2 triggers $\mathsf{.memErr}$ immediately (breaking P2), violating K1 aborts admission immediately (breaking P3), and violating K3 ($\mathsf{some}\ x \in \mathsf{prev}$) restricts the entire round to a live subset $T_{\mathrm{live}} \subseteq \mathsf{mem}$ of size at most $|\mathsf{prev}| + r_{\mathrm{rem}} = B - 1$.
Pinning only $T_{\mathrm{live}}$ (at most $B - 1 < B$ live slots) and draining slots therefore lies in $\mathcal{V}_R(P, c, m, \mathsf{mem}, \mathsf{prev})$ while forcing every probed slot to return $\mathsf{.busy}$ or fail, exhausting all $B$ tries and breaking P3.
Note that K1 and K3 forbid any wasted try within $B$ specifically because P3 guarantees write liveness up to the tight limit of $R - 1$ pinned live slots under an $R$-try cap, whereas relaxing P3 to $K < R$ concurrent pins would correspondingly admit up to $R - 1 - K$ duplicate tries.
Moreover, if an external caller queries $\mathsf{reject}_R$ past $B$ ($B \le |\mathsf{prev}|$) under any remaining outer retry count $r_{\mathrm{after}}$ (\texttt{cacheExactPastBudget}), Lean proves $\neg\mathsf{reject}_R(\mathsf{mem}, \mathsf{prev}, a)$ holds if and only if there exists a continuation $\mathsf{rest}$ such that $\mathsf{bareSetAt}$ never returns $\mathsf{.memErr}$ across all $\mathsf{pinned}$.

\subsection{Stateless Plan Checker in Megatron-LM CP}
\label{app:cp}

\textbf{Three-stage dataflow model and exact-arithmetic specification.}
A well-formed CP configuration $C = (P, n_q, n_k, b_q, b_k)$ partitions a sequence of length $S = P_q b_q = P_{kv} b_k$ across $P > 0$ GPUs into $P_q = P n_q$ query blocks and $P_{kv} = P n_k$ KV blocks under token mask $\mathsf{mask}(q, k) \in \mathbb{B}$ and block active-work summary $\widehat{M}(i, j) \in \mathbb{B}$.
A joint plan $\Pi = (\mathsf{homeQ},\allowbreak \mathsf{placeQ},\allowbreak \mathsf{placeKV},\allowbreak T)$ specifies per-Q-block merge home ranks, $P_q \times P$ and $P_{kv} \times P$ boolean block-placement bitmaps (supporting multi-GPU replication), and a $P_q \times P_{kv}$ integer tile table $T$ ($-1$ for unassigned).
Rather than gating global sums behind an oracle correctness predicate, \texttt{execJoint} models stage-wise buffer unpacking and physical $(Q, K, V)$ tensor dataflow across all three stages.
Initially, GPU $s$ holds Q-block $i$'s $b_q$ query features $Q$ if and only if $\mathsf{placeQ}[i][s] = \mathsf{true}$ and holds KV-block $j$'s $b_k$ key-value feature pairs $(K, V)$ if and only if $\mathsf{placeKV}[j][s] = \mathsf{true}$.
Stage~1 (\emph{Exchange}) unpacks the three 2D placement and tile tables to build collective schedules (failing on dimension mismatch without reading $\mathsf{homeQ}$) and materializes every block referenced by rank $r$'s assigned tiles ($T_{i,j} = r$) from local memory (when already placed on $r$) or a holder GPU into rank $r$'s local buffers $(\mathsf{locQ}_r, \mathsf{locKV}_r)$, failing ($\mathsf{none}$) if any needed block has no holder.
Stage~2 (\emph{Compute}) has no access to global $(Q, K, V)$ and reads strictly from rank $r$'s materialized buffers $(\mathsf{locQ}_r, \mathsf{locKV}_r)$ to evaluate positive exponential scores $\hat{w}_r(q,k) = \mathsf{score}(\mathsf{locQ}_r(q/b_q)[q \bmod b_q],\ \mathsf{locKV}_r^K(k/b_k)[k \bmod b_k])$ and sum its local Softmax numerator and partition sum ($\exp(\mathrm{LSE}_r(q))$) over its assigned active keys $K(r,q) = \{k < S \mid \mathsf{mask}(q,k) \wedge T_{q/b_q, k/b_k} = r\}$.
\begin{align*}
  N_r(q) &= \sum_{k \in K(r,q)} \hat{w}_r(q,k)\,\mathsf{locKV}_r^V(k/b_k)[k \bmod b_k], \\
  Z_r(q) &= \sum_{k \in K(r,q)} \hat{w}_r(q,k)
\end{align*}
Stage~3 (\emph{Merge}) unpacks the length-$P_q$ home vector $\mathsf{homeQ}$, routes each Q-block $i$'s partial results to home rank $h_i = \mathsf{homeQ}[i]$ (failing if $|\mathsf{homeQ}| \neq P_q$ or $h_i \notin [0, P)$), and writes $N_{\mathrm{dist}}(q) = \sum_{r < P} N_r(q)$ and $Z_{\mathrm{dist}}(q) = \sum_{r < P} Z_r(q)$ into GPU $h_i$'s output buffer.

Rather than specifying internal execution counts directly, \texttt{Joint\allowbreak Attn\allowbreak LSESpec} requires \texttt{execJoint} to materialize every query token $q < S$ on a unique valid output GPU and, across all positive score kernels $\mathsf{score} \in \mathbb{Z} \times \mathbb{Z} \to \mathbb{N}_{>0}$ with $\mathsf{score}(0,0) = 1$ (modeling $\exp(\langle Q_q, K_k\rangle / \sqrt{d}) > 0$ under exact arithmetic, generalized to arbitrary commutative monoids in \texttt{tableMonoidSpec\_\allowbreak iff\_\allowbreak spec}) and all input tensors $(Q, K, V)$, requires both the normalized forward output and the backward $\mathrm{LSE}$ partition sum to match single-GPU execution $(N_{\mathrm{ref}}(q), Z_{\mathrm{ref}}(q))$.
\begin{multline*}
  \mathsf{FwdRatioEq}\!\left(N_{\mathrm{dist}}(q), Z_{\mathrm{dist}}(q), N_{\mathrm{ref}}(q), Z_{\mathrm{ref}}(q)\right) \\
  \wedge\;
  Z_{\mathrm{dist}}(q) = Z_{\mathrm{ref}}(q)
\end{multline*}
Here $\mathsf{FwdRatioEq}$ compares exact rational outputs $N / Z$ via cross-multiplication (mapping empty rows with $Z = 0$ to $0$).
Including backward $\mathrm{LSE}$ equality ($Z_{\mathrm{dist}} = Z_{\mathrm{ref}}$) is essential.
A kernel-evaluated multi-rank schedule counterexample (\texttt{dupRowAssign}) confirms that when two GPUs redundantly compute the same query row, $N_{\mathrm{dist}}$ and $Z_{\mathrm{dist}}$ both double so $\mathsf{FwdRatioEq}$ still holds across all weights and values, whereas $\mathrm{LSE}$ shifts by $+\ln 2$ and silently corrupts backward gradients.

\textbf{Checker rules, sufficiency, and necessity.}
Operating solely on the coarse view $V = (P_q, P_{kv}, P, \widehat{M})$ without reading $\mathsf{mask}$, $\mathsf{chkJoint}(V, \Pi)$ (compiled via \texttt{@[export]} to flat-buffer C entry points and proven unconditionally equivalent across arbitrary raw byte and 32-bit integer buffers in \texttt{chkJointC\_\allowbreak eq\_\allowbreak chkJoint} and \texttt{chkMinC\_\allowbreak eq\_\allowbreak chkMin}) checks table dimensions (\texttt{jointShape\allowbreak OK}), placement coverage ($\mathsf{homeQ}[i] \in [0, P)$ and every Q or KV block referenced by an assigned tile has at least one holder GPU), and compute uniqueness (every active tile with $\widehat{M}(i,j)=\mathsf{true}$ satisfies $T_{i,j} \in [0, P)$).

Assuming $\widehat{M}$ conservatively covers $\mathsf{mask}$ (\texttt{Sup}, proven exact for block-aligned per-document masks in \texttt{doc\_\allowbreak cost\_\allowbreak exact}), Lean proves end-to-end sufficiency (\texttt{jointMain\_\allowbreak trace}) across arbitrary multi-step training sequences and online policy switches, using built-in contiguous fallback (\texttt{contigJoint\_\allowbreak ok}).
In addition, \texttt{guard\_\allowbreak rounds\_\allowbreak safe} and \texttt{lease\_\allowbreak safe} model zero-copy shared plan buffers across rounds, proving that checked plans remain immune to time-of-check-to-time-of-use tampering whenever the host either copies the plan to device memory before checking or enforces non-reentrant sandbox quiescence outside calls.

For necessity, under an exact block summary (\texttt{Exact}) on $\widehat{M}$, Lean proves exact equivalence directly on \texttt{execJoint} (\texttt{jointEquiv}, and even for any single fixed positive score kernel in \texttt{jointEquiv\_\allowbreak kernel}).
\begin{align*}
  &\mathsf{chkJoint}(C.\mathsf{view}(\widehat{M}), \Pi) = \mathsf{true} \\
  &\quad\iff \mathsf{JointAttnLSESpec}(C, \mathsf{mask}, \Pi)
\end{align*}
Furthermore, without assuming \texttt{Exact}, Lean proves view-relative exactness for $b_q, b_k > 0$ (\texttt{jointEquiv\_\allowbreak view}), establishing that $\mathsf{chkJoint}(C.\mathsf{view}(\widehat{M}), \Pi) = \mathsf{true}$ holds if and only if $\Pi$ satisfies $\mathsf{Joint\allowbreak Attn\allowbreak LSESpec}(C, \mathsf{mask}, \Pi)$ across every $\mathsf{mask}$ covered by $\widehat{M}$ ($\mathsf{Sup}$), and likewise proves multi-head exactness across $H > 0$ heterogeneous per-head masks sharing $\Pi$ under their union summary (\texttt{jointEquiv\_\allowbreak multiHead}).
Violating table dimensions, $\mathsf{homeQ}$ bounds, or Q/KV placement coverage for any assigned tile prevents Stage~1 buffer unpacking and materialization or Stage~3 output routing ($\mathsf{execJoint} = \mathsf{none}$ in \texttt{jointReject\_\allowbreak bad\_\allowbreak shape}, \texttt{bad\_\allowbreak home}, \texttt{missing\_\allowbreak Q}, and \texttt{missing\_\allowbreak KV}), whereas leaving an unassigned padding block unplaced passes cleanly.
When Stage~1 and Stage~3 succeed but an active tile $(i, j)$ lacks a valid rank (including $-1$), \texttt{Exact} yields an unmasked pair $(q_0, k_0)$ inside $(i, j)$.
Evaluating \texttt{execJoint} on zero tensors $Q = \mathbf{0}, K = \mathbf{0}$ (giving uniform positive weights $\mathsf{score}(0,0) = 1 = e^0$) and the one-hot value tensor $V(k) = \mathbb{I}[k = k_0]$ cancels the positive denominator $Z_{\mathrm{dist}}(q_0) = Z_{\mathrm{ref}}(q_0)$ to force the token pair's execution count to equal $1$ (\texttt{tableAttnLSESpec\_\allowbreak iff\_\allowbreak spec}), failing whenever $(i,j)$ is skipped or assigned out of range (\texttt{jointReject\_\allowbreak bad\_\allowbreak rank}).

\subsection{Verification Effort, TCB, and Assumptions}
\label{app:tcb}

\textbf{Proof artifact breakdown.}
The Lean~4 verification suite totals 9,206 lines of code across 51 modules.
CacheLib accounts for 5,063 lines across 23 modules, comprising 1,200 lines of trusted models, specifications, checker definitions, and \texttt{@[export]} C bindings (plus 420 lines for deployability reflection checks), 2,726 lines of mechanized proofs, and 717 lines of kernel-evaluated (\texttt{decide +kernel}) positive, attack, and over-strict-checker witness tests.
Megatron-LM CP accounts for 4,143 lines across 28 modules, comprising 1,305 lines of trusted models, specifications, and \texttt{@[export]} C bindings, 2,355 lines of mechanized proofs across 34 top-level theorems, and 483 lines of \texttt{decide +kernel} witness tests.

\textbf{TCB and modeling boundaries.}
All 5,081 lines of auxiliary invariants, lemmas, C-export refinement theorems, and proof scripts sit outside the TCB because they are checked from scratch by the Lean~4 kernel.
Transferring these guarantees to production execution relies on the Lean kernel and C code generator, sandbox memory and timeout isolation ({\sys} sandbox), faithful execution of host mechanism primitives, and three explicit modeling abstractions.
First, in CacheLib, per-class calls serialize under \texttt{lruMutex\_}, $\mathsf{pinned}$ models the set of slots held by concurrent readers during a \texttt{set} call's eviction poll, and two-phase timestamp-sorted LRU reconstruction is modeled as an atomic \texttt{LruOK} transition (abstracting away the 64-retry slab-walk bail-out during concurrent slab rebalancing).
Second, in CP, \texttt{JointAttn\allowbreak LSESpec} models exact arithmetic rather than floating-point reduction rounding ($\sim 10^{-7}$ across reduction orders), requires the block summary $\widehat{M}$ to cover all attention heads in the CP group (proven both sufficient and necessary under the cross-head union summary in \texttt{jointEquiv\_\allowbreak multiHead}), and maps locally empty query rows ($Z_r(q) = 0$) to zero (verified NaN-free on our FlexAttention backend).
Third, to guard against model-to-host integration drift around our Lean-compiled C checkers, we cross-check the Lean definitions against concrete kernel-evaluated counterexamples and end-to-end fault injection (\autoref{sec:eval:recovery}).

\end{document}